\documentclass[aps,prb,10pt,twocolumn,superscriptaddress,floatfix,%
               nofootinbib]{revtex4-2}

\usepackage{amsmath,amssymb}
\usepackage{graphicx}
\usepackage{bm,booktabs,braket}
\usepackage[colorlinks=true,citecolor=blue,linkcolor=blue,urlcolor=blue]{hyperref}

\newcommand{\R}{{\bm{R}}}

\renewcommand{\d}{{\bm{\delta}}}
\newcommand{\e}{{\bm e}}

\newcommand{\K}{{\boldsymbol{K}}}

\renewcommand{\k}{{\boldsymbol{k}}}
\newcommand{\q}{{\boldsymbol{q}}}
\newcommand{\rr}{{\bm{r}}}

\newcommand{\sig}{\sigma}

\newcommand{\sigzero}{\sigma_0}
\newcommand{\Res}{\mathrm{Re}\,\sigma}
\newcommand{\Ims}{\mathrm{Im}\,\sigma}

\begin{document}

\title{Static and dynamic optical response of symmetric and symmetry-broken twisted bilayer graphene}

\author{Miguel S\'anchez S\'anchez}
\affiliation{Instituto de Ciencia de Materiales de Madrid (ICMM), CSIC,
             E-28049 Madrid, Spain}

\author{Igor Vasilevskiy}
\affiliation{Quantum Advanced Research Center (QuARC), CSIC,
             E-28049 Madrid, Spain}
\affiliation{Instituto de Ciencia de Materiales de Madrid (ICMM), CSIC,
             E-28049 Madrid, Spain}

\author{Suheng Xu}
\affiliation{Department of Physics, Columbia University, New York, New York 10027, USA}

\author{Jos\'e Gonz\'alez}
\affiliation{Instituto de Estructura de la Materia (IEM), CSIC,
             E-28006 Madrid, Spain}

\author{Dmitri N. Basov}
\affiliation{Department of Physics, Columbia University, New York, New York 10027, USA}

\author{Tobias Stauber}
\email{tobias.stauber@csic.es}
\affiliation{Quantum Advanced Research Center (QuARC), CSIC,
             E-28049 Madrid, Spain}
\affiliation{Instituto de Ciencia de Materiales de Madrid (ICMM), CSIC,
             E-28049 Madrid, Spain}

\date{December 12, 2026}

\begin{abstract}
We discuss the static and dynamic optical response of symmetric and
symmetry-broken twisted bilayer graphene within an atomistic Hartree-Fock theory.
For symmetric mean-field solutions, we observe a strong renormalization
of the density of states and of the Drude weight, especially close to
the bare magic angle, with renormalization factors of up to twenty.
The Drude weight is combined with the Kramers-Kronig transform of the
regular conductivity to construct the RPA loss function for twist
angles $1.41^\circ$ and $1.08^\circ$. At charge neutrality, the
Fermi-surface Drude weight vanishes and we analyze finite-frequency
structures through the reactive optical response. At finite doping,
the loss spectra show the coupling between intraband charge motion and
interband transitions. For the symmetry-broken solutions, the
valley-polarized response is predominantly Drude-like at finite doping,
whereas the intervalley-coherent state retains a narrow screened
interband resonance. 
\end{abstract}
\maketitle

\section{Introduction}
\label{sec:intro}

A small twist or lattice mismatch between two atomically thin crystals
produces a moir\'e superlattice that reconstructs their electronic bands.
This provides a way to tune interactions and optical response in graphene
and other van der Waals materials, including semiconductor transition-metal
dichalcogenides~\cite{Jung2014,Carr2017,Kennes2021,MakShan2022}.
Twisted bilayer graphene (TBG) is a particularly well-studied
example~\cite{AndreiMacDonald2020}, with correlated, topological,
superconducting, phenomena emerging from its narrow
bands~\cite{Bernevig2021TBG1,ShavitBerg2021,
ScheurerSamajdar2020,ChoiNadjPerge2019,JiangAndrei2019,WongYazdani2020}.
Understanding its optical response requires accounting for both the
interaction-induced reconstruction of these bands and the Coulomb field
generated by the induced charge.

For graphene, the sensitivity of the low-energy spectrum to the twist angle
was established in early studies of TBG~\cite{LopesdosSantos2007,Shallcross2008,Mele2010,LopesdosSantos2012}.
Tight-binding and continuum calculations subsequently showed that the Dirac
velocity is strongly renormalized and that narrow bands emerge at special
``magic'' angles~\cite{Trambly2010,SuarezMorell2010,Bistritzer2011}, while a
closed-form understanding of the magic-angle sequence is obtained in the
chiral limit~\cite{Tarnopolsky2019}.  Scanning tunneling spectroscopy revealed
the associated evolution of van Hove singularities with twist
angle~\cite{Li2010}.  The observation of correlated insulating states and
superconductivity near $\theta\simeq 1.1^\circ$
~\cite{Cao2018correlated,Cao2018superconductivity} then established moir\'e
flat bands as a central setting for strongly interacting electron physics.

Optical and charge-response measurements provide a complementary way to probe both single-particle transitions and collective charge dynamics in TBG.  The optical conductivity, Drude weight, and plasmon spectrum of TBG were analyzed in
Ref.~\cite{Stauber2013} and subsequent work identified quasi-flat plasmonic
bands~\cite{Stauber2016}, intrinsically undamped plasmons in narrow electronic
bands~\cite{Lewandowski2019,Khaliji20}, chiral electrodynamic response
~\cite{Stauber2018,StauberLowGomezSantos2020}, chiral resonances and a
Condon instability~\cite{StauberSmallScience2023}, the
influence of tunneling asymmetry and ground-state
charge inhomogeneity~\cite{Novelli2020}, and an intrinsic acoustic plasmon
branch~\cite{Cavicchi2024}. Moiré miniband reconstruction can also generate satellite plasmons and produce substantial changes in the collective response as the chemical potential is varied~\cite{Tomadin2014}. Finally, the crossover
from acoustic plasmons to electronic sound has recently been discussed in graphene systems~\cite{Menabde2021,BarconsRuiz2023}. 

These developments have been accompanied by
real-space imaging of plasmons in twisted bilayers~\cite{Hu2017}, direct
observation of moir\'e-controlled nano-light propagation~\cite{Sunku2018},
interband collective excitations near the magic angle~\cite{Hesp2021}, and
chiral and slow plasmons~\cite{Huang2022}.  Nano-optical experiments have
meanwhile become quantitative probes of an  underlying band renormalization and plasmonic polarization sensing resolves electrostatic superlattice
potentials~\cite{Zhang2025PRX}. Finally, the work of Xu \emph{et al.}~\cite{Xu2026} measures plasmon dynamics in monolayer
and bilayer graphene using terahertz spacetime metrology where the extracted
Drude weights exceed the noninteracting values, especially near neutrality. The wider context---plasmonics
and photonics in two-dimensional materials---is surveyed in
Ref.~\cite{GarciaDeAbajo2025}.

The moir\'e bands entering low-energy theories need not coincide with
the bare single-particle bands.  Self-consistent
Hartree--Fock treatments that retain the remote bands show that Fock-exchange
processes between the active flat bands and the high-energy sector can
substantially broaden the central bands, renormalize their wave functions, and
enlarge the gaps to the remote bands~\cite{vafek20,SanchezSanchezDiaz2024,SanchezSanchez2025,SanchezSanchezStauber2026}.
This normal-state renormalization is therefore essential when constructing
controlled flat-band effective descriptions and when interpreting response
functions in the magic-angle regime.  

Moir\'e systems are also candidates for \emph{low-loss} plasmonics.  A low-loss collective mode requires both a root of the real dielectric
function and sufficiently small absorption relative to the reactive
slope. Ordinary metals fail
this test because of interband and phonon-assisted
absorption~\cite{KhurginSun2010,KhurginBoltasseva2012,Allen2015,StauberPeres2008},
which has motivated systematic searches for materials in which those channels
are closed leading to band-structure-engineered layered
metals~\cite{Gjerding2017}, high-throughput screening for lossless
metals~\cite{HuLossless2022}, argentene~\cite{Sundararaman2020},
solid-state defect lattices~\cite{Ghorashi2024} and
Li-intercalated hexagonal boron nitride~\cite{Loncaric2018,Rukelj2020}; see
also Refs.~\cite{Thygesen2017,JablanChang2015} for the underlying
first-principles and nonlinear response.  Narrow bands are attractive here
because the plasmon can be pushed below the interband
onset~\cite{Lewandowski2019,Papaj2020}, and alkali intercalation of moir\'e
heterostructures has recently been proposed as a concrete route to that
regime~\cite{Ghorashi2025}.  The optical spectra below contain both low-absorption windows and absorbing continua. 

This paper accompanies a Letter~\cite{CompanionPRL} that develops a
two-moment description of the reactive zeros and their connection to
quantum geometry. The studies share Hartree--Fock optical input and
selected spectra. Here, we examine the DOS, Drude weight, anisotropic
conductivity, and intraband--interband response over twist angle,
screening, and filling, together with gated--ungated comparison for the Coulomb propagator.

The present paper is organized as follows. Section~\ref{sec:model}
introduces the atomistic model and Hartree--Fock treatment.
Section~\ref{sec:fermi-renorm} compares Fermi velocity renormalization in
single-layer and twisted bilayer graphene. Sections~\ref{sec:dosdrude} and \ref{sec:sigma} discuss the density of
states, Drude weight, and optical conductivity. Section~\ref{sec:loss}
constructs the RPA loss and follows its evolution with filling. The appendices give the anisotropy, DOS transition analysis, the IVC loss-peak analysis, and numerical fit parameters.

\section{Atomistic model and Hartree-Fock treatment}\label{sec:atomistic}\label{sec:model}
In order to unambiguously include the effect of the exchange interaction between the flat and remote bands, we start from the non-interacting tight-binding model
\begin{align}
H_0=-\sum_{n,m}\sum_{i,j}\sum_{\sigma}t_{n,m}^{i,j}\psi^\dagger_{n,i,\sigma}\psi_{m,j,\sigma}\;,
\end{align}
where the hopping matrix element $t_{n,m}^{i,j}$ only depends on the vector between the two lattice sites, i.e., $t_{n,m}^{i,j}=t(\R_n-\R_m+\d_i-\d_j)$ with $\R_n$ denoting the lattice vector of unit cell $n$ and $\d_i$ the position of lattice site $i$ with respect to the origin of the unit cell. The spin is labeled by $\sigma$. We use the Slater-Koster parametrization
\begin{align}
\nonumber
t(\rr)= t_\parallel e^{\frac{a_{0}-r}{r_0}} \Big(1- \left(\frac{\rr\cdot\e_z}{r}\right)^2\Big) + t_\perp e^{\frac{d_{\perp}-r}{r_0}} \left(\frac{\rr\cdot\e_z}{r}\right)^2,
\end{align}
where $a_0=1.42$\r{A} is the C-C distance, $r_0=0.319a_0$ the decay parameter, and $d_\perp=3.34$\r{A} denotes the interlayer distance. We further set $t_\parallel=2.7$eV and $t_\perp=-0.48$eV for the symmetric solutions \cite{Moon13}.

We write the total Hamiltonian as $H=H_0 + H_{\rm int}$ where the interaction term is split into a long-ranged Coulomb interaction and a short-ranged on-site Hubbard term, $H_{int} =H_V+H_U$, with
\begin{align}
H_V&=\frac{1}{2}\sum_{(n,i)\ne(m,j)}V_{n,m}^{i,j}\,\delta n_{n,i}\delta n_{m,j}\;,\\
H_U&=U\sum_{n,i}\delta n_{n,i,\uparrow}\delta n_{n,i,\downarrow}\;.
\end{align}
Here, $\delta n_{n,i,\sigma}=\psi^\dagger_{n,i,\sigma}\psi_{n,i,\sigma}-1/2$ and $\delta n_{n,i}=\sum_\sigma\delta n_{n,i,\sigma}$. The background is one electron per carbon site, also for doped states. The on-site matrix element is excluded from $H_V$ and represented by $U$. The Coulomb potential only depends on the distance between the two lattice sites, $V_{n,m}^{i,j}= v(|\R_n - \R_m +\d_i-\d_j|) $, and is implemented by the double-gated potential\cite{Throckmorton12}
\begin{align}
v(|\rr|)=\frac{e^2}{4\pi \varepsilon_0 \epsilon}\sum_{n} \frac{(-1)^n}{|\rr+ n\xi \boldsymbol{{z}}|} \xrightarrow[r \gg \xi]{} \frac{e^2}{4\pi\varepsilon_0\epsilon} \frac{2\sqrt{2}e^{{-\pi r/\xi}}}{ \xi\sqrt{r/\xi}}\;,
\nonumber
 \end{align}
where $\epsilon\to\epsilon_{\rm HF}$ screens the Hartree--Fock interaction, $\varepsilon_0$ is the vacuum permittivity, and $\xi=10$~nm is the gate-to-gate separation. The sheet lies midway between the gates. The dielectric constant used later in the response kernel is denoted $\epsilon_{\rm RPA}$. 

\subsection{Symmetric solution}
The optical response is now discussed within the self-consistent Hartree-Fock approximation implementation FORGE \cite{Stauber25} which obeys all crystallographic and valley symmetries following Ref. \onlinecite{SanchezSanchez2025}. The chemical potential is set at the neutrality point and the Dirac-cones are thus preserved with a renormalized Fermi velocity and band width. These features will also manifest themselves in the optical response.

To cover the maximal range of the long-ranged Coulomb interaction, we choose $\epsilon=\infty$ (without interaction), $\epsilon=10$ (hBN substrate together with internal screening by electronic polarization not contained in the mean-field treatment) and $\epsilon=5$ (hBN substrate only). Reported values of the Hubbard $U$ in twisted bilayer systems vary \cite{Rademaker18,Rademaker19,Gonzalez21,Adhikari24}, but if only the symmetric state is discussed, $U$ can be seen as a simple regularization parameter of the Coulomb interaction at $r=0$ and has only a minor effect due to the inhomogeneous density distribution within the moir\'e unit cell. We choose $U=4$eV for $\epsilon=10$\cite{Gonzalez21} and $U=9$eV for $\epsilon=5$\cite{Wehling11,Schuler13}.

\subsection{Symmetry-broken states}
\label{sec:symbroken}

The symmetry-broken mean-field solutions shall be discussed within the approach outlined in Ref.~\onlinecite{SanchezSanchezDiaz2024} where twisted bilayer
graphene was considered under hydrostatic pressure at the magic-angle condition
$\theta = 3.5^\circ$. Concretely, we will study the ground-state at integer filling factor $\nu=-2$ for $\epsilon=15,20$ and on-site Hubbard interactions $U=4$eV. Depending on the initial seed of the self-consistency process, we find two different solutions and when choosing the solution with lowest energy, we find a phase transition between the two interaction strengths $\epsilon=15$ and $\epsilon=20$.

In the hole-doped regime, there is thus a quantum critical point separating the strong-coupling regime with an intervalley-coherent (IVC) ground state from the weak-coupling regime where the ground state is instead valley polarized (VP). Most significantly, this quantum phase transition implies a change in the symmetry of the bands, which are $C_6$-invariant for low dielectric screening, but only invariant under reflection by a mirror plane for larger dielectric screening. We will discuss the optical properties below and above this phase transition and show that they are fundamentally different from each other. 
\section{Fermi velocity renormalization in Dirac systems}
\label{sec:fermi-renorm}
Exchange interaction can change the band dispersion without opening a gap which is the regime relevant to the symmetry-preserving solutions. Before discussing the DOS and Drude weight, we compare the familiar
velocity enhancement in single-layer graphene with the renormalization of
the moir\'e bands. In TBG, the latter involves both intralayer and interlayer
couplings and can be much larger than the change of the
monolayer velocity.

\subsection{Single-layer graphene}
Fermi velocity renormalization in single-layer graphene was predicted
by Gonz\'alez \emph{et al.}~\cite{Gonzalez94} and subsequently observed
through measurements of the cyclotron mass~\cite{Elias11}, scanning
tunneling spectroscopy~\cite{Li09,Chae12}, angle-resolved photoemission
\cite{Siegel2011}, quantum capacitance~\cite{Yu13}, and Landau-level
spectroscopy~\cite{Faugeras15}. Terahertz measurements probe the same
renormalization through the Drude response~\cite{Whelan20}. More recently,
energy- and momentum-resolved tunneling with the quantum twisting
microscope resolved interaction-induced changes of the Dirac dispersion
at room temperature~\cite{lee2025revealingelectronelectroninteractionsgraphene}.

For an unscreened Dirac cone, the leading logarithmic correction is
\begin{equation}
 \frac{v_F^*(k)}{v_F}
 =1+\frac{e^2}{16\pi\varepsilon_0\epsilon\hbar v_F}
 \ln\frac{\Lambda}{k},
 \label{eq:slg-fermi-renorm}
\end{equation}
where $v_F$ is the bare monolayer velocity, $k$ is measured from the
Dirac point, and $\Lambda$ is an ultraviolet momentum cutoff. The
background dielectric constant $\epsilon$ reduces the Coulomb interaction. Additional screening, including that due to metallic gates, limits the
long-wavelength enhancement. Extensions beyond the leading logarithm and
lattice Hartree-Fock calculations describe how the renormalization depends
on momentum and screening~\cite{Gonzalez99,Stauber2017}.

\begin{figure}[t]
\centering
\includegraphics[width=0.99\columnwidth]{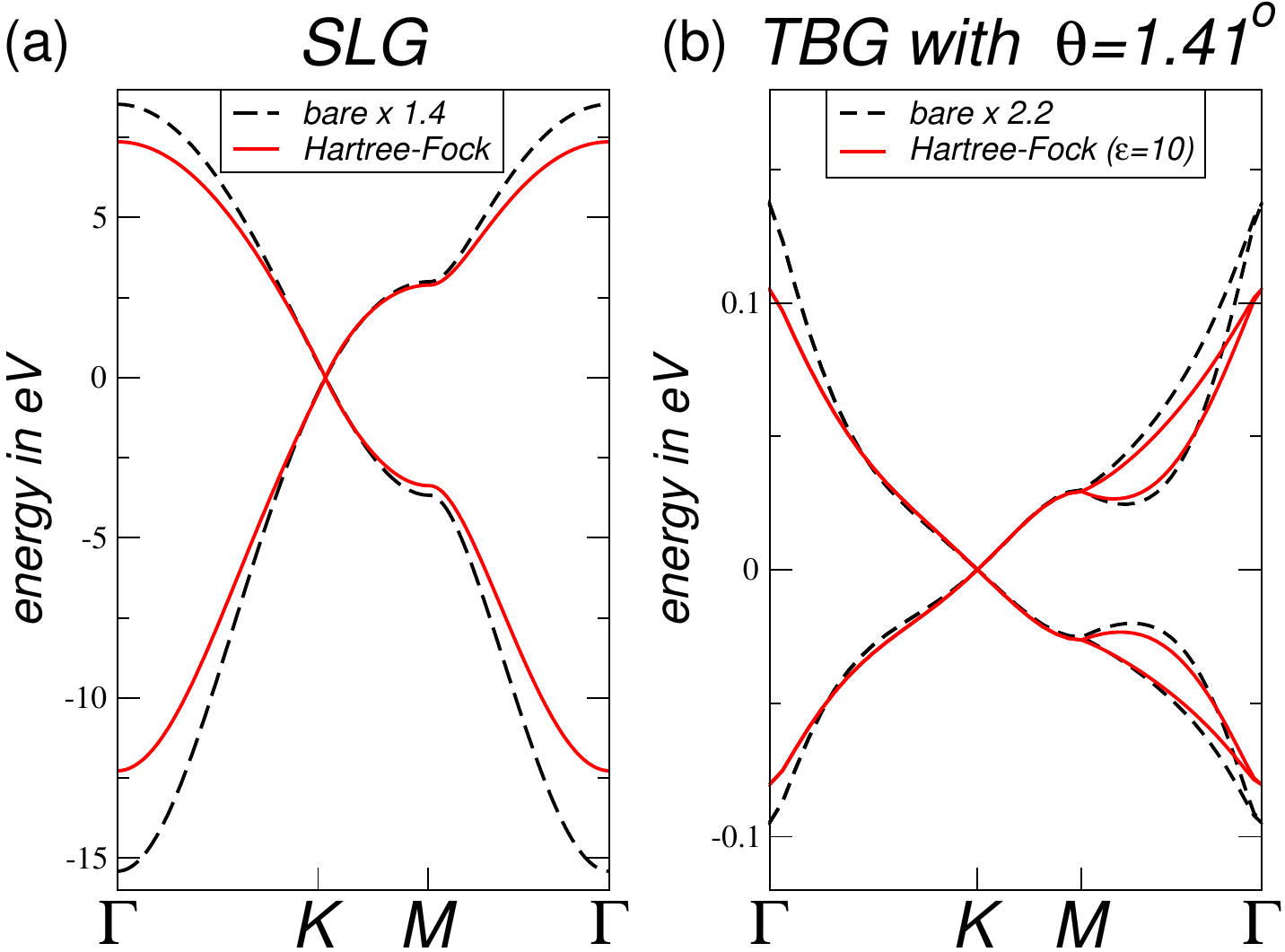}
\caption{Hartree--Fock bands (solid red) compared with uniformly rescaled
bare bands (dashed black). (a) Single-layer graphene at $\epsilon=5$ and
$U=9$~eV, with a bare-band scale factor of $1.4$. (b) Twisted bilayer
graphene at $\theta=1.41^\circ$, $\epsilon=10$, and $U=4$~eV, with a scale
factor of $2.2$.}
\label{fig:fermi-renorm}
\end{figure}

An atomistic description fixes the high-energy scale through the lattice,
rather than treating $\Lambda$ as an adjustable parameter. In graphene,
this scale is of order $|\K|=4\pi/(3a)$, with $a=\sqrt{3}a_0$ the lattice
constant~\cite{Stauber2017}. Eq.~\eqref{eq:slg-fermi-renorm} applies near
the Dirac point. Over a finite energy range, however, much of the
renormalized dispersion can be represented approximately by increasing
the hopping amplitude. Fig.~\ref{fig:fermi-renorm}(a) illustrates this
comparison between the Hartree-Fock bands and uniformly rescaled bare
bands. The rescaling captures the overall widening, while the actual
velocity enhancement remains momentum dependent.

\subsection{Twisted bilayer graphene}
In the symmetric TBG state, the Dirac cones remain gapless but their
velocity is strongly reduced by interlayer hybridization. It is useful
to distinguish the monolayer parameter $v_F$ from the resulting moir\'e
Dirac velocity $v_D$. In the leading continuum approximation,
\begin{align}
 v_D&=v_F F(\lambda_0,\lambda_1),\nonumber\\
 F(\lambda_0,\lambda_1)&=
 \frac{1-3\lambda_1^2}{1+3(\lambda_0^2+\lambda_1^2)},
 \label{eq:moire-dirac-velocity}
\end{align}
where $\lambda_i=w_i/(\hbar v_F k_\theta)$ and
$k_\theta=2|\K|\sin(\theta/2)$. Here, $w_0$ and $w_1$ denote tunneling
between equal and opposite sublattices, respectively, as defined in the continuum model \cite{Koshino2018}. Their ratio is
$\kappa=w_0/w_1$. For $w_0=w_1$, Eq.~\eqref{eq:moire-dirac-velocity}
reduces to the original Bistritzer-MacDonald result~\cite{Bistritzer2011};
the unequal-coupling extension is discussed in
Ref.~\onlinecite{Koshino2018}.

Exchange changes $v_F$, $w_0$, and $w_1$ together. Renormalization-group
calculations show that the tunneling ratio $\kappa$ decreases, moving the
effective model toward the chiral limit~\cite{vafek20}. The full atomistic
Hartree-Fock calculation includes exchange with the remote bands and
allows these changes to be obtained without an arbitrary band cutoff
\cite{SanchezSanchez2025,SanchezRenorm2025}. 

The effective ratios
$\lambda_i^*=w_i^*/(\hbar v_F^*k_\theta)$ decrease and the magic angle
shifts to smaller twist angles \cite{SanchezRenorm2025}. The size of this shift depends on the screening and on the underlying hopping model. At a fixed twist angle, the corresponding velocity ratio is
\begin{equation}
 \frac{v_D^*}{v_D}=
 \frac{v_F^*}{v_F}
 \frac{F(\lambda_0^*,\lambda_1^*)}{F(\lambda_0,\lambda_1)}.
 \label{eq:moire-velocity-renorm}
\end{equation}
Near the bare magic angle, $F$ is small, so even moderate changes of the
microscopic couplings can produce a large relative enhancement of
$v_D$. 

 At $\theta=1.41^\circ$, Fig.~\ref{fig:fermi-renorm}(b) shows that
multiplying the bare-band energies by $2.2$ approximately reproduces the
Hartree--Fock dispersion for $\epsilon=10$ and $U=4$~eV. This is the same
twist angle and interaction parameters used in the corresponding DOS and
Drude-weight comparison below.

Band widening affects the DOS and the Drude weight differently. If the
energies and velocities were uniformly multiplied by a factor $s>1$,
then at zero temperature and fixed filling the DOS at the corresponding
Fermi energy would decrease by $1/s$, while the Drude weight would
increase by $s$. This follows from the one inverse-energy factor in the
DOS and the two velocity factors in the Drude weight. The actual
Hartree-Fock bands need not obey a uniform rescaling, especially close
to the magic angle; the following section evaluates both observables
from the calculated bands.

\begin{figure}[!tbp]
  \centering
  \includegraphics[width=0.99\columnwidth]{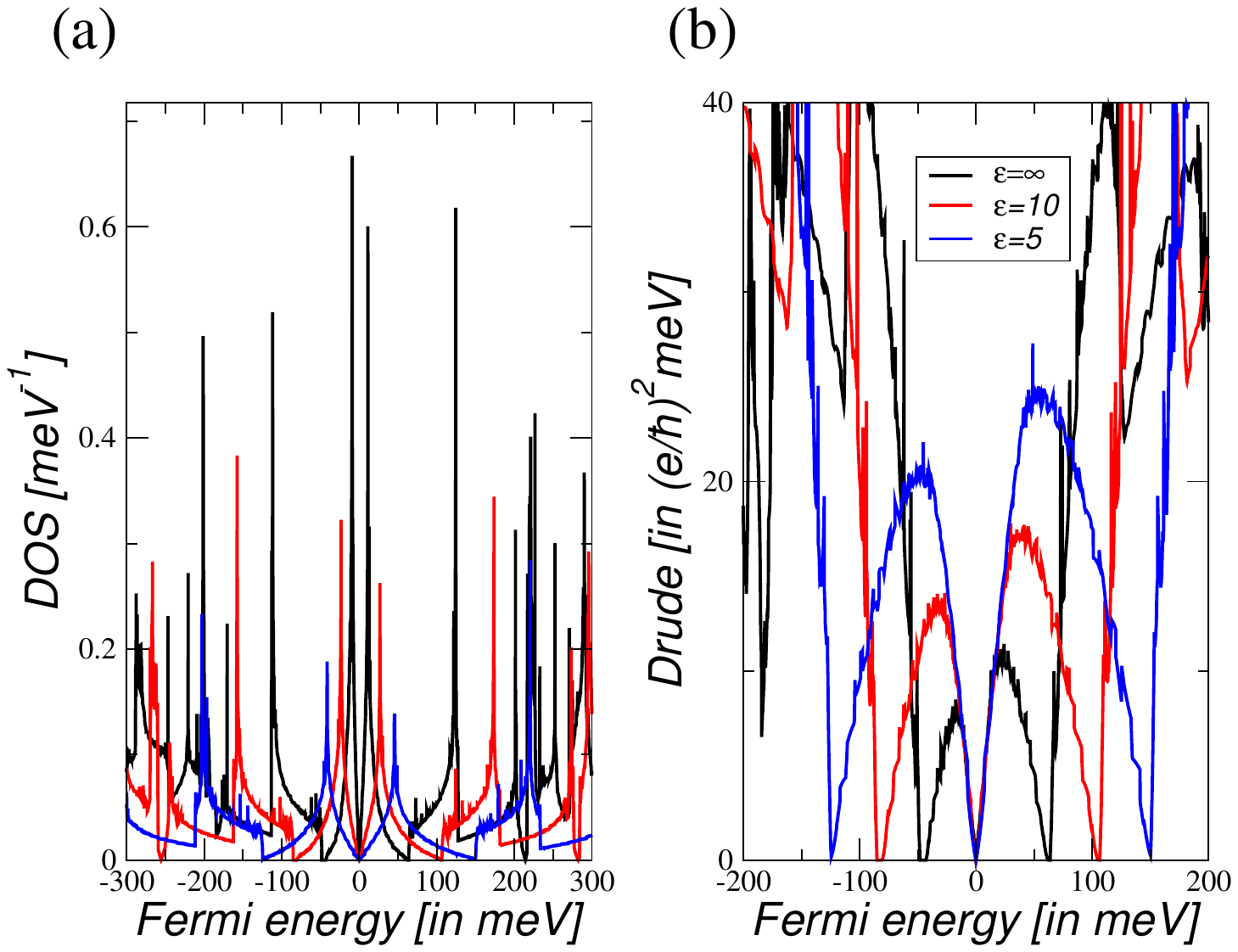}
  \caption{(a) Density of States (DOS) per moir\'e unit cell, in units of $meV^{-1}$ as function of the Fermi energy for twist angle $\theta=1.41^\circ$ for $\epsilon=\infty$ (black curve), $\epsilon=10$ (red curve), and $\epsilon=5$ (blue curve). (b) Drude weight in units of $(e/\hbar)^2$meV for the same parameters.
  }
  \label{fig:1.41}
\end{figure}

\begin{figure}[!tbp]
  \centering
  \includegraphics[width=0.99\columnwidth]{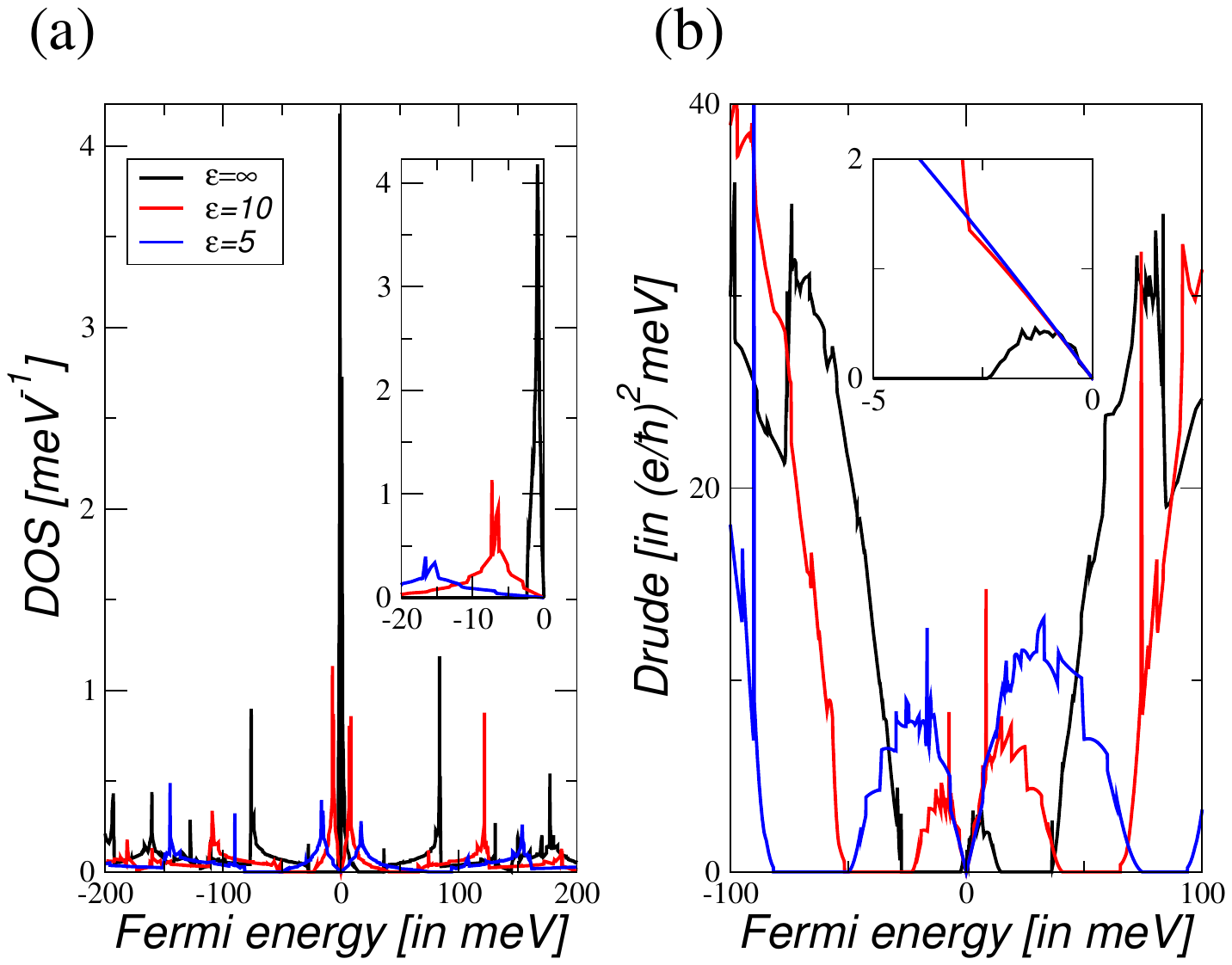}
  \caption{(a) Density of States (DOS) per moir\'e unit cell, in units of $meV^{-1}$ at charge neutrality $\nu=0$ as function of the Fermi energy for twist angle $\theta=1.08^\circ$ for $\epsilon=\infty$ (black curve), $\epsilon=10$ (red curve), and $\epsilon=5$ (blue curve). (b) Drude weight in units of $(e/\hbar)^2$meV for the same parameters. The insets show the close-up of the flat hole-band.
  }
  \label{fig:1.08}
\end{figure}
\begin{figure}[!tbp]
\centering
\includegraphics[width=0.99\columnwidth,trim=20bp 35bp 80bp 52bp,clip]{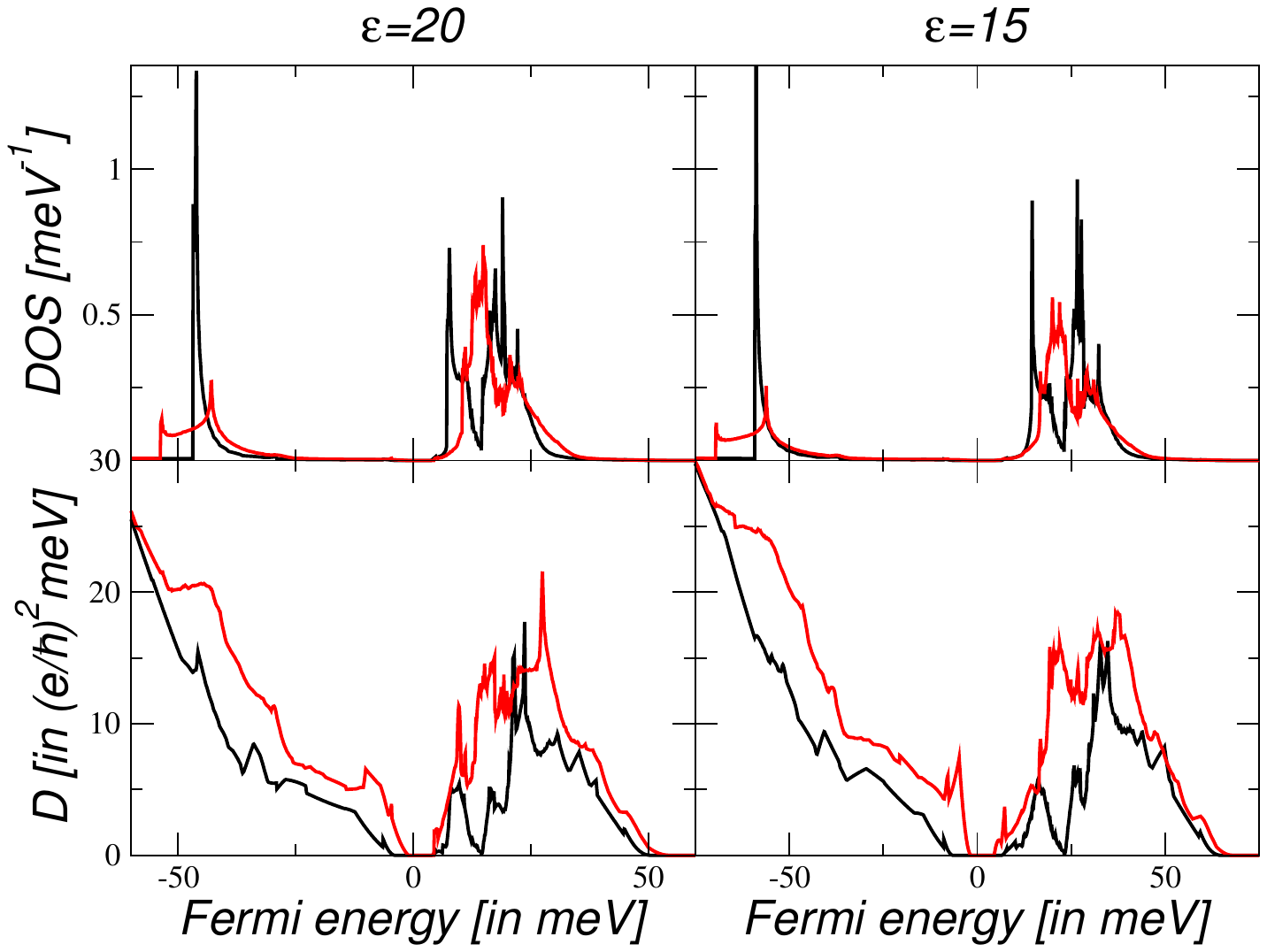}
\caption{Upper panels: The Density of States (DOS) per moir\'e unit cell, in units of $meV^{-1}$ at $\epsilon=20$ (left) and $\epsilon=15$ (right) for the IVC (black) and VP (red) phase at half hole-filling $\nu=-2$ as function of the Fermi energy within the flat band. Lower panels: The corresponding Drude weights in units of $(e/\hbar)^2$meV.}
\label{Fig:DrudeDosCompare}
\end{figure} 
\section{Renormalization of DOS and Drude weight}\label{sec:dosdrude}
We now evaluate the effect of band renormalization on the density of states (DOS)
\begin{align}
\rho(\mu)=\frac{g_s}{N_c}\sum_{\k,n}\delta(\epsilon_{\k,n}-\mu)\;,    
\end{align}
and the Drude weight\cite{Stauber18,Stauber20}
\begin{align}
\label{DrudeFormula}
D_{ii}(\mu)=e^2\frac{g_s}{\mathcal A}\sum_{\k,n}|\langle\k, n|v_{\k}^i|\k,n\rangle|^2\partial_\mu f(\epsilon_{\k,n}-\mu)\;,
\end{align}
with $g_s=2$ denoting the spin-degeneracy, $\mathcal A=N_cA_m$ the sample area with $A_m$ the area of the moir\'e unit cell, $N_c$ the number of unit cells, $\mu$ the chemical potential/Fermi energy, and $f$ the Fermi function. The sum runs over the Bloch momenta $\k$ in the first moir\'e Brillouin zone and the moir\'e band index $n$. The velocity vertex $\hbar v_\k^i=\partial H_\k^{\mathrm{MF}}/\partial k_i$ is defined with respect to the self-consistent Hartree-Fock Hamiltonian. The states $|\k,n\rangle$ are eigenstates of $H_\k^{\mathrm{MF}}$ with eigenenergies $\epsilon_{\k,n}$. Self-consistency is performed only at
$\nu=0$ for the symmetric solutions and at $\nu=-2$ for the
symmetry-broken solutions. The chemical-potential sweeps below change
the occupations while keeping the corresponding Hartree-Fock Hamiltonian
fixed. We expect these calculations to capture the qualitative evolution, but quantitative predictions would require a self-consistent treatment of doping-induced changes in the bands, order parameters, and phase stability.

We first compare these quantities for the symmetric solutions at two twist
angles, using the Hartree--Fock bands obtained at charge neutrality
\cite{SanchezSanchez2025}. The first twist angle, $\theta=1.41^\circ$, is above the magic angle regime, the second twist angle, $\theta=1.08^\circ$, is in the magic angle regime of the non-interacting Hamiltonian. We choose $N_c=900$ and $N_c=144$ for $\theta=1.41^\circ$ and $\theta=1.08^\circ$, respectively.

We will then also discuss two symmetry broken states, the valley-polarized (VP) and the intervalley coherent state (IVC) \cite{Kang19,seo19,Bultinck20,bernevig321}, at half-filled hole doping at the magic angle. In order to reduce the computational load, we follow the approach of Ref. \onlinecite{SanchezSanchezDiaz2024} as outlined above and use a pressure-induced magic-angle regime with $N_c=3600$ for the static comparison.

\subsection{Symmetric solution}
For $\theta=1.41^\circ$, the DOS and Drude weight retain their main
spectral structure while their energy and amplitude scales change.
Fig.~\ref{fig:1.41} compares the bare case ($\epsilon=\infty$, black)
with the Hartree-Fock results at $\epsilon=10$ (red) and $\epsilon=5$
(blue). These changes reflect the approximate band widening illustrated
in Fig.~\ref{fig:fermi-renorm}(b).

Close to the (bare) magic angle, the differences between the bare and renormalized observables can be very large as seen in Fig.~\ref{fig:1.08}(b) and the inset, i.e., at $\theta=1.08^\circ$ we obtain $0.4(e/\hbar)^2$meV for the maximal Drude weight in the hole-sector in the bare case, whereas one gets  $4(e/\hbar)^2$meV and  $8(e/\hbar)^2$meV for the renormalized case with $\epsilon=10$ and $\epsilon=5$, respectively. This large renormalization is due to the almost flat hole band with $~2.5$meV band-width without interaction, highlighted in the inset of Fig.~\ref{fig:1.08}(a). 

\subsection{Symmetry-broken states}
The DOS and Drude weight shall also  be discussed for the symmetry-broken
mean-field solution of Ref. \onlinecite{SanchezSanchezDiaz2024}. The main focus is on whether one can distinguish the different phases from static quantities. 

In Fig. \ref{Fig:DrudeDosCompare}, we compare the DOS and Drude weight for $\nu=-2$ (half-filled hole doping) for the two different phases, the intervalley coherence (IVC) and the valley polarized (VP) phase. For the weak-coupling regime $\epsilon=20$, the VP phase is energetically more stable, the IVC solution is favored at $\epsilon=15$. Still, by choosing an appropriate seed in the self-consistency procedure, we can discuss both phases for the same dielectric constant for better comparison. The valley polarized phase further displays nematicity and we only show the averaged Drude weight to simplify the discussion (the anisotropy of the response is discussed in Appendix~\ref{sec:biref}). 

Although the two phases are energetically almost degenerate, there are clear differences: (i) The valence band of the IVC phase is narrower and shows a pronounced peak in the hole-regime of the DOS compared to the VP phase. For $\epsilon=15$, e.g., the spike reaches up to $6.44\,\mathrm{meV}^{-1}$ for the IVC phase, compared to $0.256\,\mathrm{meV}^{-1}$ for the VP phase. (ii) The Drude weight for VP is greater than the one for IVC. 

We observe a certain continuity of the DOS and Drude weight as function of the dielectric constant $\epsilon$ for the VP and IVC phase. In the following, we will therefore only discuss the physical solution, i.e., the VP-phase for $\epsilon=20$ and the IVC-phase for $\epsilon=15$.

\section{Optical conductivity}
\label{sec:sigma}

In this Section, we will discuss the renormalization of the optical conductivity from the Kubo formula. The relation between band renormalization and optical response has an important precedent in monolayer graphene. Perturbative calculations of the
neutral optical conductivity require both self-energy and vertex corrections~\cite{Mishchenko2008,Sheehy2009,SodemannFogler2012}. However, for our self-consistent Hartree-Fock approach, we do not perform an additional dynamical electron--hole vertex calculation \cite{Stauber2017,Kang26}.

We calculate the regular real part of the conductivity from the Kubo
formula and obtain the imaginary part from the Kramers--Kronig relation
and the Drude weight. We discuss the symmetric solutions first, followed
by the symmetry-broken states. 

\subsection{Kubo formula}
With time dependence $e^{-\mathrm{i}\omega t}$ and the linear response relation for the current density, $j_i=-\chi_{ii'}A_{i'}$, where $A_{i'}$ denotes the gauge field and summation over repeated indices is implied, the local ($\q=0$) conductivity tensor is given by
\begin{equation}
\sigma_{ii'}(\omega)= i \frac{\chi_{ii'}(\omega)}{\omega+i0^+} 
\label{KuboConductivity}
,\end{equation}
with axis indices $i,i'=x,y$. The physical sheet response includes a diamagnetic contact term and the retarded paramagnetic response
\begin{align}\label{KuboCurrent}
 \chi_{ii'}(\omega)&=\chi^{\rm dia}_{ii'}+ e^2
\frac{g_s}{\mathcal A}\sum_{\k,n\ne m}
 \frac{f_m-f_n}{\hbar\omega+i0^+-\Delta_{nm}}\notag\\
 &\quad\times v^i_{mn}v^{i'}_{nm},\qquad
 \Delta_{nm}=\epsilon_{\bm k,n}-\epsilon_{\bm k,m},
\end{align}
where $f_n=f(\epsilon_{\bm k,n}-\mu)$, $v^i_{mn}=\langle\bm k,m|v_\k^i|\bm k,n\rangle$ and further notation follows the one of the previous section. The diamagnetic part is
\begin{equation*}
 \chi^{\rm dia}_{ii'}=\frac{e^2}{\hbar^2}\frac{g_s}{\mathcal A}
 \sum_{\k,n}f_n\left\langle\k,n\left|
 \frac{\partial^2 H_\k^{\mathrm{MF}}}{\partial k_i\partial k_{i'}}
 \right|\k,n\right\rangle .
\end{equation*}
The imaginary part of $\chi_{ii'}$ is characterized by a delta-function which can be resolved semi-analytically by triangularization \cite{StauberSmallScience2023}. 

\subsection{Real part of the conductivity}
\begin{figure}[!tbp]
  \centering
  \includegraphics[width=0.99\columnwidth]{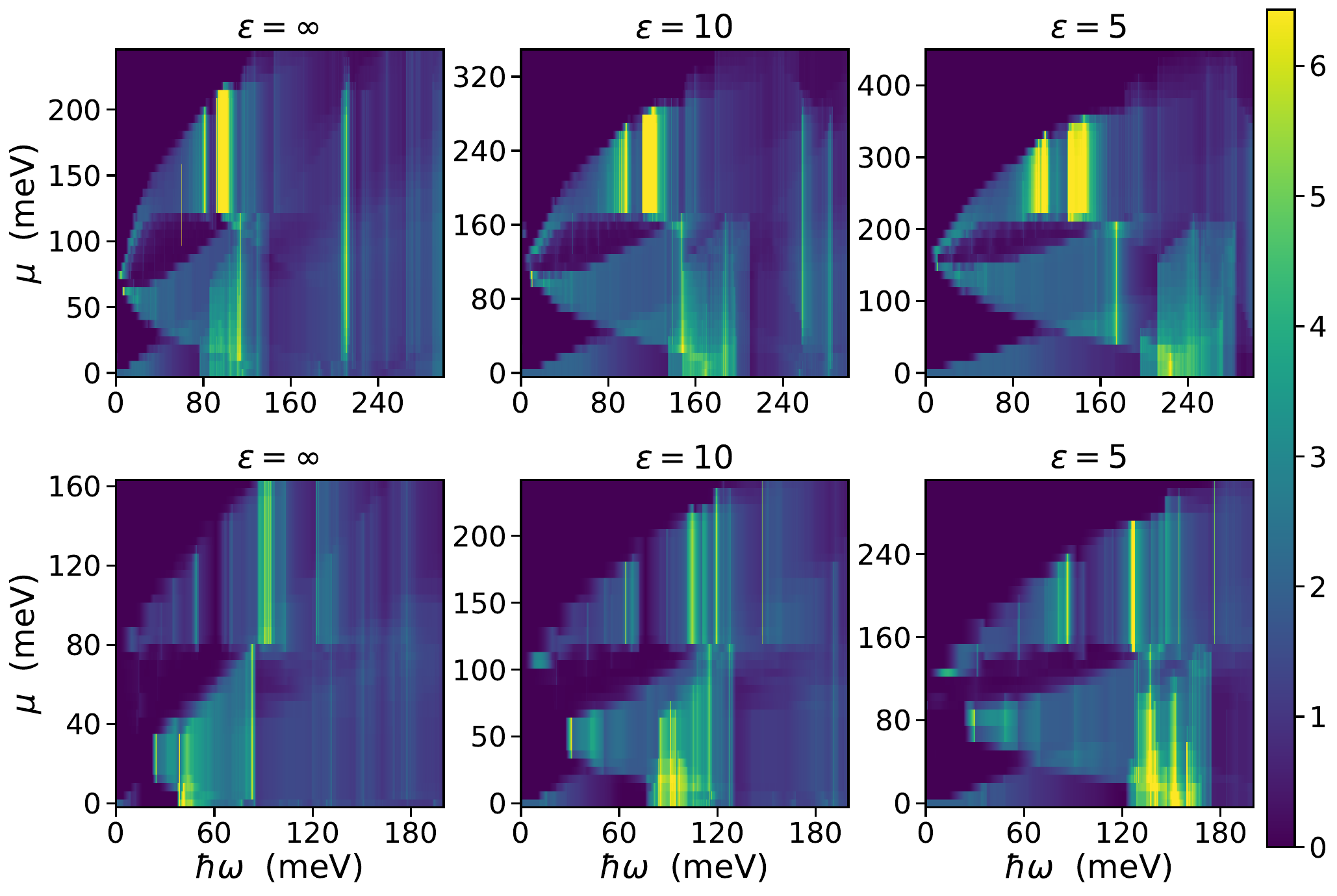}
  \caption{$\Res^{\mathrm{reg}}_{ii}(\mu,\omega)$ in units of $\sigzero=\frac{e^2}{4\hbar}$. Rows: $\theta = 1.41^\circ$ (top) and
  $1.08^\circ$ (bottom); columns: $\epsilon = \infty$ (left), $10$ (center),  and $5$ (right). Note that
  the $\mu$ range is that of each dataset and therefore differs from panel to
  panel due to the band-widening.}
  \label{fig:resigma}
\end{figure}
Separating the Drude peak from the finite-frequency (regular) absorption, the real part
of the longitudinal conductivity is given by
\begin{align}
  \Res_{ii}(\omega)&=\pi D_{ii}\,\delta(\omega)+\Res^{\mathrm{reg}}_{ii}(\omega)\;.
  \label{eq:resigma}
\end{align}
Here, $D_{ii}$ is the Drude weight of Sec.~\ref{sec:dosdrude}, while $\Res^{\mathrm{reg}}_{ii}=-{\rm Im}\,\chi_{ii}(\omega)/\omega$ contains the finite-frequency regular optical absorption with the current-current response of Eq.~\eqref{KuboCurrent}. 

Fig.~\ref{fig:resigma} shows the density plot of $\Res^{\mathrm{reg}}_{ii}$ as function of the chemical potential $\mu$ and photon energy $\hbar\omega$ in units of $\sigzero=\frac{e^2}{4\hbar}$, the absorption of neutral graphene. At $\mu=0$, the conductivity shows the universal plateau of $\Res=2\,\sigzero$ for $\omega\to0$, characteristic for a Dirac spectrum. The absorption edge opens with increasing $\mu$, and does \emph{not} follow the naive Pauli-blocking line $\hbar\omega=2\mu$. This already signals that the optical response cannot be interpreted in terms of isolated, unrenormalized Dirac cones \cite{Stauber2013}.

The interaction dependence of the maps is that of the underlying
Hartree-Fock bands, i.e., exchange with the remote bands moves the interband
separations and also slightly affects the matrix elements, i.e., the progression
from $\epsilon=\infty$ to $\epsilon=10$ and $\epsilon=5$ is a reconstruction of the spectrum rather than a broadening of it. 

Nevertheless, comparing the three columns of Fig.~\ref{fig:resigma}, the interaction does not create new structures, i.e., the same objects appear in every panel - the Pauli-blocked lens around neutrality, the
bright vertical band of the flat-to-remote transition, and the weaker line
above it - displaced to higher energy and stretched in $\mu$ by roughly the
same factor.  The natural scale is the interband transition energies
$\Delta E_1$ that connect the van Hove singularities of the flat valence band to the van Hove singularity of the remote conduction band. At $\theta=1.41^\circ$, the rescaling can be made
quantitative by matching the $\epsilon=10$ and $\epsilon=\infty$ maps onto the
$\epsilon=5$ map by a single common factor applied to both axes. Expressed on the respective $\epsilon=10$ and $\epsilon=\infty$ energy scales, this gives $\Delta E_1^{\rm scaled}=194$ and $113$~meV against $\Delta E_1=197$ and $134$~meV, i.e., agreement to about $2\%$ and $16\%$. The residual mismatch is due to the exchange interaction that moves the remote bands out by different amounts, a consequence of the unequal exchange shifts of the different bands. At $\theta=1.08^\circ$ the collapse is good between $\epsilon=5$ and $10$ but fails for $\epsilon=\infty$, whose flat band is so narrow that the low-energy part of the map is qualitatively different.

A more stable comparison is the ratio between the two twist angles, $\Delta E_1(1.41^\circ)/\Delta E_1(1.08^\circ)=1.58,\;1.54,\;1.55$ for $\epsilon=\infty,\,10,\,5$. The ratio is approximately constant over an interaction strength that moves the transition itself by a factor two. This ratio suggests an approximate common scale, however, it does not imply a full collapse of the optical or loss spectra, whose weights and collective shifts also change with the interaction strength.

\subsection{Imaginary part of the conductivity}
\begin{figure}[!tbp]
  \centering
  \includegraphics[width=0.99\columnwidth]{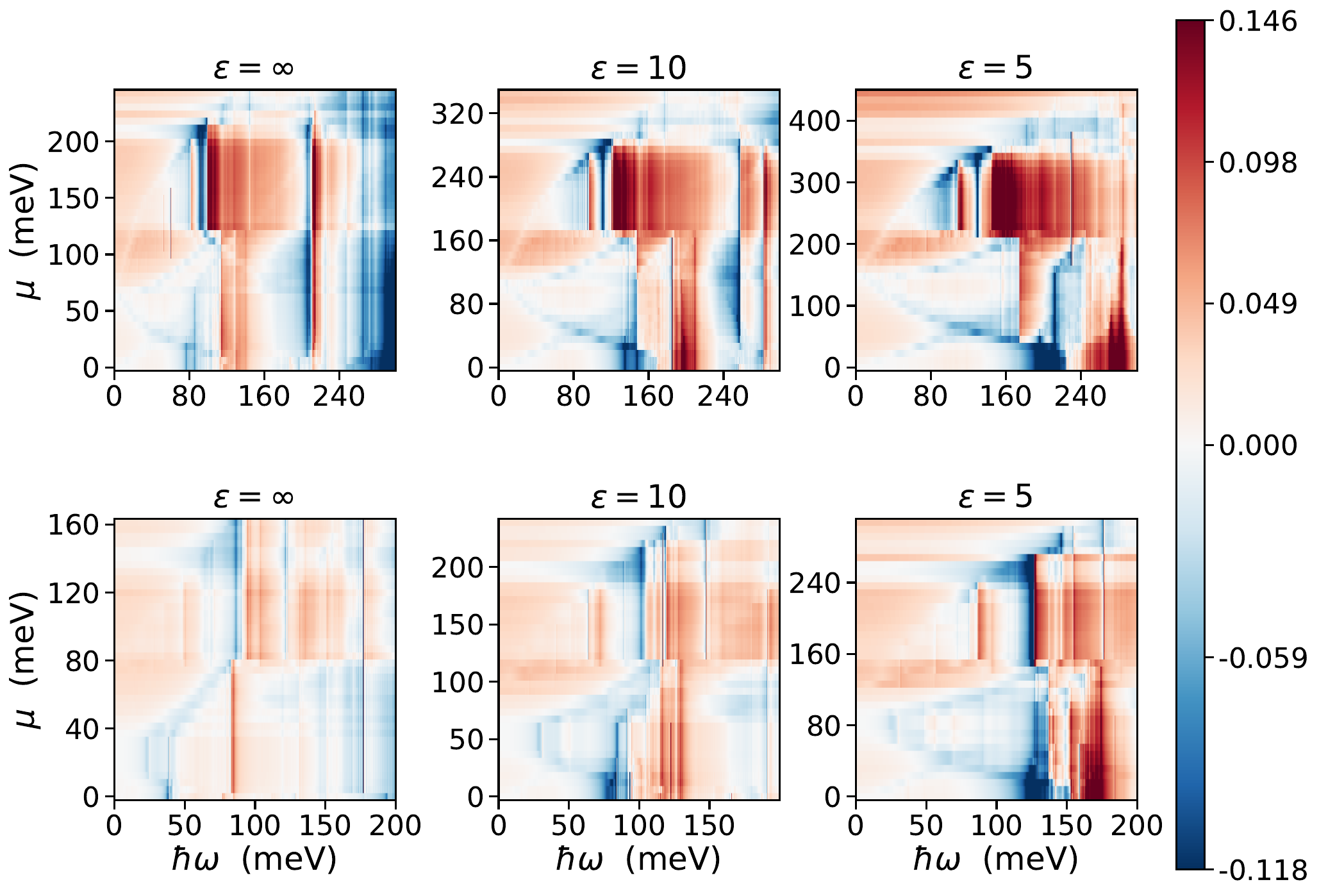}
  \caption{$\omega\,\Ims$ in units of $(e/\hbar)^2\,\mathrm{eV}$, same rows
  and columns as Fig.~\ref{fig:resigma}. White corresponds to zero, but
  the limits are asymmetric and shared over all six panels.}
  \label{fig:imsigma}
\end{figure}
Causality relates the real and imaginary parts of the conductivity. Separating the Drude peak, one obtains 
\begin{equation}
  \mathrm{Im}\,\sigma_{ii}(\omega)=\frac{D_{ii}}{\omega}+\mathrm{Im}\,\sigma^{\mathrm{reg}}_{ii}(\omega)
  \label{eq:imsigma}
\end{equation}
with the regular Kramers-Kronig part
\begin{equation}
  \mathrm{Im}\,\sigma^{\mathrm{reg}}_{ii}(\omega)
  = -\frac{2\omega}{\pi}\,\mathcal P
  \int_{0}^{\infty} d\Omega\,
  \frac{\mathrm{Re}\,\sigma^{\mathrm{reg}}_{ii}(\Omega)}{\Omega^2-\omega^2} .
\end{equation}
Since $\mathrm{Im}\,\sigma^{\mathrm{reg}}_{ii}(\omega\to0)\to0$, this provides the usual definition of the Drude weight
\begin{equation}
  D_{ii}=\lim_{\omega\to0}\omega\,\mathrm{Im}\,\sigma_{ii}(\omega)\;.
  \label{eq:drudeweight}
\end{equation}

Fig.~\ref{fig:imsigma} shows the density plot of
$\omega\,\Ims(\omega)$ as function of the chemical potential $\mu$ and photon energy $\hbar\omega$ in units of $(e/\hbar)^2\,\mathrm{eV}$.  The low-frequency plateau is given by the HF-renormalized Drude weight and therefore fixes the restoring scale of the intraband
plasmon. Hence, an $\epsilon$-dependent change of this plateau is already a
signature that the subsequent plasmon shift cannot be attributed solely to
the explicit $1/\epsilon$ factor of the Coulomb interaction. 

As in the real part, the main finite-frequency structures of the imaginary
part persist across the three interaction strengths. Their smooth
evolution suggests that intermediate spectra can be approximately
interpolated.

\subsection{Optical conductivity of the symmetry-broken states}
\begin{figure}[!tbp]\centering
  \includegraphics[width=0.99\columnwidth]{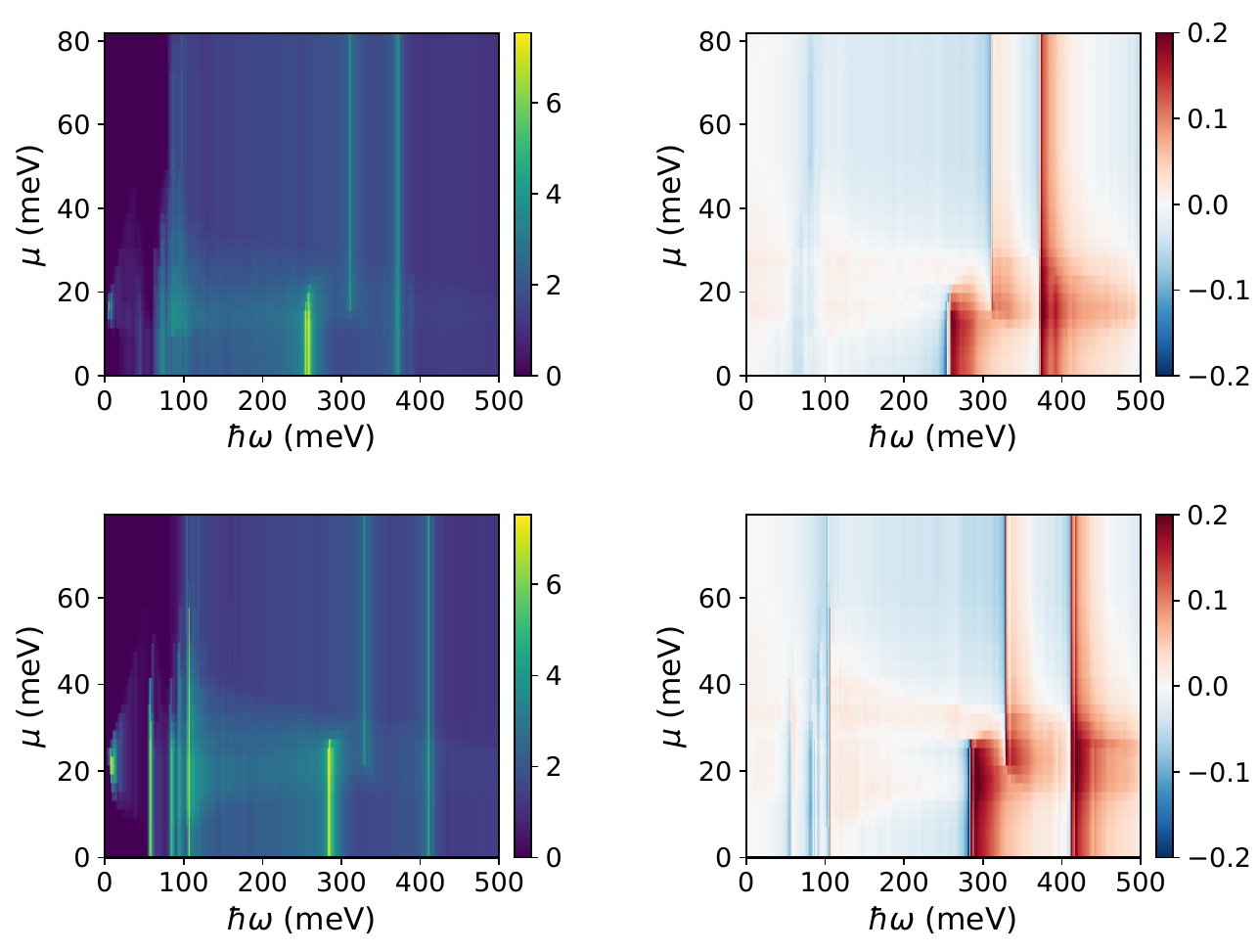}
  \caption{Left hand side: $({\rm Re}\,\sig_{xx}^{\mathrm{reg}}+{\rm Re}\,\sig_{yy}^{\mathrm{reg}})/2$ in units of $\sigma_0$. Right hand side: $\omega\,({\rm Im}\,\sig_{xx}+{\rm Im}\,\sig_{yy})/2$ in units
  of $(e/\hbar)^2$eV. For both columns: valley-polarized, $\epsilon=20$ (top) and
  intervalley-coherent, $\epsilon=15$ (bottom) solution.}
  \label{fig:sbre}
\end{figure}
Figure~\ref{fig:sbre} compares the isotropic part of the optical
conductivity for the VP and IVC solutions. Unlike the symmetric solutions,
both states have a gap at their reference filling. 

The VP and IVC solutions are correlated insulators at filling factor $\nu=-2$ and show absorption onsets
at $18.5$~meV (VP) and $53.3$~meV (IVC); a more prominent VP feature occurs at higher energy. The interband absorption of IVC has narrow structures near $58$ and $106$~meV, whereas the low-energy VP absorption is spread over a broad continuum. This difference is consistent with the pronounced IVC peak in the hole-sector density of states.

\section{Loss function}
\label{sec:loss}

We now use the optical conductivity as the input for the standard
long-wavelength RPA description of the charge response, first discussed
in Ref.~\cite{Stauber2013} for twisted bilayer graphene.
Unless a direction is specified, we use $\sigma=(\sigma_{xx}+\sigma_{yy})/2$ and $D=(D_{xx}+D_{yy})/2$. For the nematic VP state this defines a scalar response from the averaged conductivity; directional loss instead uses $\sigma_L=\hat q_i\sigma_{ij}\hat q_j$, as in Appendix~\ref{sec:biref}. 
The local approximation neglects the $q$ dependence of $\sigma$ and local-field (umklapp) corrections. It is reliable for $q$ well below the moir\'e reciprocal-lattice vector, $|\bm G_M|\simeq0.73$~nm$^{-1}$ at $1.41^\circ$ and $0.56$~nm$^{-1}$ at $1.08^\circ$; loss features at $q\gtrsim0.3$~nm$^{-1}$ should therefore be regarded as qualitative.
For wave number $q$ measured from the $\Gamma$ point and assuming an ungated Coulomb propagator, we have
\begin{equation}
 \varepsilon(q,\omega)=1+i\frac{\Lambda_{\rm u}(q)}{\omega}\sigma(\omega)\;,
 \qquad \Lambda_{\rm u}(q)=\frac{q}{2\varepsilon_0\epsilon_{\rm RPA}}\;.
 \label{eq:eps}
\end{equation}
The energy-loss function is then given by
\begin{equation}
 S(q,\omega)=-\mathrm{Im}\,\varepsilon^{-1}(q,\omega)\;.
 \label{eq:lossdef}
\end{equation}
In the low-frequency Drude regime, where interband absorption is suppressed and the interband contribution to $\Ims$ is negligible relative to $D/\omega$, the two-dimensional plasmon obeys
\begin{equation}
 \omega_p^2(q)\simeq\Lambda_{\rm u}(q)D\;.
 \label{eq:drudeplasmon}
\end{equation}
The loss function then reads
\begin{equation}
  S(q,\omega)=\frac{\pi}{2}\,\omega_p\,\delta(\omega-\omega_p)\;.
  \label{eq:Sdrude}
\end{equation}

The dependence of the loss function on the dielectric constant is two-fold. First, it controls the strength of the interaction in the Hartree-Fock problem and therefore changes the quasiparticle bands, wave functions, current matrix elements, regular
absorption, and Drude weight.  Second, it appears
explicitly in the Coulomb prefactor of Eq.~\eqref{eq:eps}.  The loss-function
columns are therefore \emph{not} a pure RPA screening sweep performed with a
fixed conductivity. The optical input itself is different for the three interaction strengths.

This distinction is most transparent in the Drude regime.  Since
$\Ims\simeq D(\epsilon)/\omega$, the plasmon condition gives
schematically
$\omega_p^2\propto D(\epsilon)q/\epsilon$,
so that between two interaction strengths
\begin{equation}
 \frac{\omega_p(\epsilon_1)}{\omega_p(\epsilon_2)}
 \simeq
 \left[
 \frac{D(\epsilon_1)}{D(\epsilon_2)}
 \frac{\epsilon_2}{\epsilon_1}
 \right]^{1/2}\;.
 \label{eq:plasmonEpsilonRatio}
\end{equation}
Only if the conductivity were independent of interaction, this would reduce
to the familiar $\epsilon^{-1/2}$ scaling.  Here, the Fock correction changes
the Drude weight at the same time as the explicit Coulomb restoring force
changes. The two effects reinforce one another, which explains why the displacement of the plasmonic resonance across the $\epsilon$ columns should be compared with the low-frequency plateaus in
Fig.~\ref{fig:imsigma}, rather than with $1/\sqrt{\epsilon}$ alone.

For the nominally noninteracting $\epsilon=\infty$ conductivity dataset we
use $\epsilon=50$ in Eq.~\eqref{eq:eps}, as a finite weak-interaction RPA reference; this loss-function column is labelled
$\epsilon=50$.  The remaining columns use the Hartree-Fock conductivities and RPA
screening factors corresponding to $\epsilon=10$ and $5$.
Thus $(\epsilon_{\rm HF},\epsilon_{\rm RPA})=(\infty,50),(10,10),(5,5)$; the single $\epsilon$ label in the comparisons denotes these paired choices. The figures show the loss functions for
$\mu\simeq0$, $50$, $100$, $150$ and $200\,\mathrm{meV}$.

\subsection{Finite-frequency reactive weight}
The loss maps contain finite-frequency structures that are not related to the typical Drude weight. In order to understand these features, we extend the intra-band plasmon condition, Eq. \ref{eq:drudeplasmon}, to finite frequency:
\begin{equation}
 \omega^2=\Lambda_{\rm u}(q)\chi(\omega)\;,\;
 \chi(\omega)=\omega\,\Ims.
 \label{eq:plasmongen}
\end{equation}
In the static limit $\chi\to D$, this reduces to the Drude result.

We now linearize near a downward zero of $\chi(\omega)$:
\begin{equation}
 \chi(\omega)\simeq\bar\sigma(\bar\omega-\omega),\qquad
 \bar\sigma=-\left.\frac{d\chi}{d\omega}\right|_{\bar\omega}>0.
 \label{eq:chilin}
\end{equation}
The slope $\bar\sigma$ has units of conductivity and is tabulated in
$\sigma_0=e^2/(4\hbar)$. Inserting the tangent gives
\begin{equation}
 \omega_p(q)=\frac{-u+\sqrt{u^2+4u\bar\omega}}{2},\qquad
 u=\Lambda_{\rm u}(q)\bar\sigma.
 \label{eq:dispfit}
\end{equation}
The intercept $\chi_0=\bar\sigma\bar\omega$ is a finite-frequency fit
parameter. It is not the Fermi-surface Drude weight and cannot determine
the true $q\to0$ limit at neutrality. The mode energy approaches
$\hbar\bar\omega$ in the formal large-$q$ continuation of the tangent.
Nevertheless, a positive interval of $\Ims$ does not guarantee a root at every
momentum as the full condition $\Lambda_{\rm u}\Ims/\omega=1$ must
hold. A weakly damped mode additionally requires small absorption.

With the dynamical weight of Eq.~\eqref{eq:chilin}, the positive-frequency mode contribution in the lossless limit becomes
\begin{equation}
  S(q,\omega)=\frac{\pi}{2}\,\omega_p\,Z(q)\,\delta(\omega-\omega_p),
  \qquad
  Z=\frac{2\omega_p}{2\omega_p+u},
  \label{eq:Sffdw}
\end{equation}
with $\omega_p$ given in Eq.~\eqref{eq:dispfit}. Eliminating $u$
through that root, the residue takes the parameter-free form
\begin{equation}
  Z(q)=\frac{2(\hbar\bar\omega-\hbar\omega_p)}{2\hbar\bar\omega-\hbar\omega_p}
      =\frac{2(1-r)}{2-r},
  \qquad r\equiv\frac{\omega_p}{\bar\omega},
  \label{eq:residue}
\end{equation}
which depends on the interband plasmon and saturation energy. Note that it does not directly depend on the Coulomb propagator. 
The weight $Z$ is unity for $r=0$ and vanishes linearly as $r\to1$. The mode, therefore, loses its weight as it flattens. 

\begin{figure}[!tbp]
  \centering
  \includegraphics[width=0.99\columnwidth]{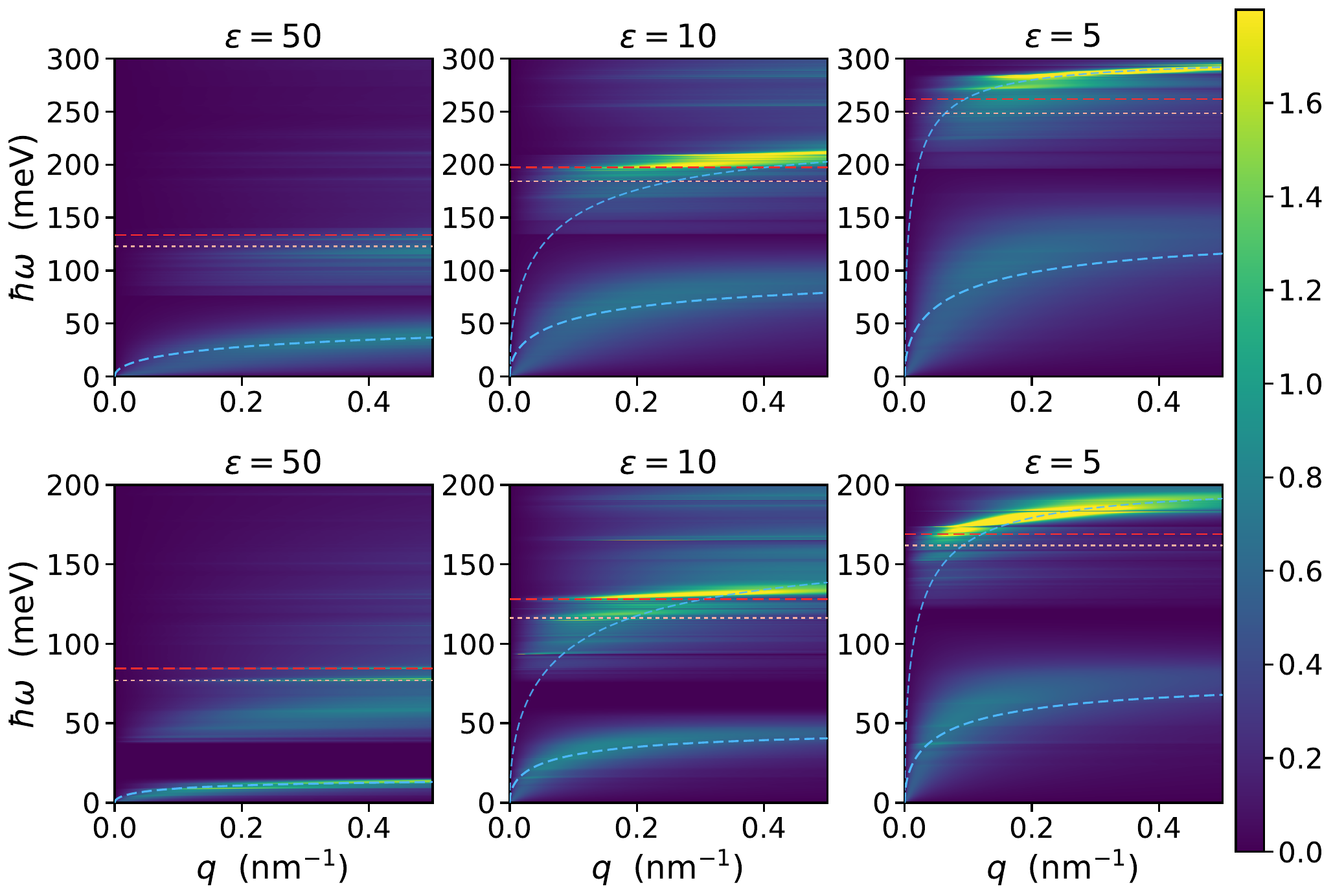}
  \caption{Loss function $S(q,\omega)=-\mathrm{Im}\,\varepsilon^{-1}$ at
  $\mu=0$. Rows: $\theta=1.41^\circ$ (top) and $1.08^\circ$ (bottom).
  Columns: $\epsilon=50$ (left), $10$ (center), $5$ (right). At neutrality, the Fermi-surface Drude
  weight vanishes, so there is no intraband plasmon and no red
  Drude-dispersion curve. The blue dashed lines are the
  dispersions of Eq.~\eqref{eq:dispfit} obtained from the finite-frequency
  weights $\bar\sigma\bar\omega$ of Table~\ref{tab:zeros}, one for each retained downward zero of
  $\chi=\omega\,\Ims$. The thin red dashed lines are the
  interband transitions of the density of states, Eq.~\eqref{eq:dEdos} and
  Fig.~\ref{fig:dosgaps}, $\Delta E_1$ (long-dashed) and $\Delta E_2$ (short-dashed).}
  \label{fig:loss0}
\end{figure}
\subsection{Zero doping}
At charge neutrality, the Fermi-surface Drude weight vanishes, but the loss maps
still contain finite-frequency structures that can be fitted by Eq. (\ref{eq:dispfit}). The fitting procedure and results for $\mu=0$ are outlined in the Appendix; see Fig.~\ref{fig:loss0fits} and Table~\ref{tab:zeros}. For $\epsilon=5$ and $10$, the downward zeros are readily identified.
For the weak-interaction reference ($\epsilon=50$ in RPA), several zeros
lie close together and the loss is weak and diffuse, so only the lowest
branch is retained.

Remarkably, the slope $\bar\sigma$ at the first zero is nearly constant across all six datasets, $\bar\sigma=2.0$ - $3.1\,\sigzero$, i.e., of the order of the universal
conductivity $2\sigzero$ of a Dirac point. The zero energy $\hbar\bar\omega$ instead grows strongly as
$\epsilon$ decreases, by a factor of $2.5$ at $1.41^\circ$ and $4.9$ at
$1.08^\circ$. The associated weight $\bar\sigma\bar\omega$ also grows. Notice that the endpoint $\hbar\bar\omega$ is independent of the RPA-propagator. 

There are also additional zeros in $\Ims$ for $\mu=0$, not related to the universal absorption plateau, but due to interband
absorption. The interband-plasmons are composed by transitions between the flat-band and remote-band of the spectrum \cite{Stauber2016,Hesp2021}, and the relevant scales can be read off
the density of states, shown in Figs. \ref{fig:1.41} and \ref{fig:1.08}. The spikes originating from Van Hove singularities of the flat and remote bands are now connected to yield
\begin{align}
  \Delta E_1 &= E_{c2}-E_{v1}, &
  \Delta E_2 &= E_{c1}-E_{v2},
  \label{eq:dEdos}
\end{align}
i.e.,\ from the flat valence band to the remote conduction band and from the
remote valence band to the flat conduction band.  Because the spectrum shows approximate particle-hole symmetry, the two transitions are similar, both growing considerably with the interaction strength.  The values are collected and shown in the Appendix.

The DOS differences marked in Fig.~\ref{fig:loss0} approximately locate
the high-energy loss structures at weak interaction. They are energy
markers, however, rather than optically weighted transition energies.
A collective resonance can be blue-shifted relative to the corresponding
optical absorption because the induced longitudinal field opposes the
polarization and adds a restoring force. This depolarization shift depends
on the Coulomb propagator; the gated--ungated comparison in
Sec.~\ref{app:gated} isolates its effect at fixed optical input. 
\begin{figure}[!tbp]
  \centering
  \includegraphics[width=0.99\columnwidth]{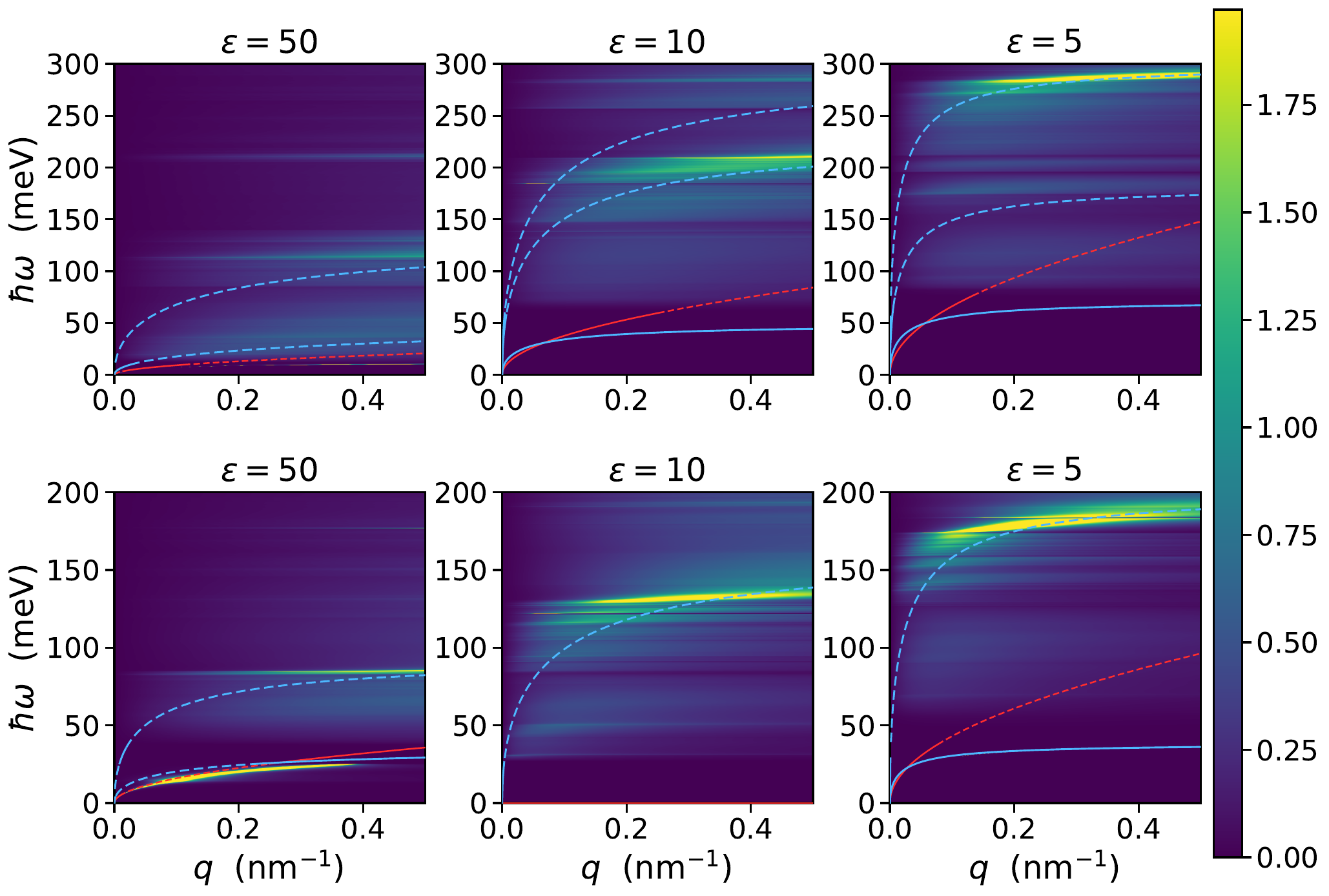}
  \caption{$S(q,\omega)$ at $\mu=50\,\mathrm{meV}$; rows and columns as in
  Fig.~\ref{fig:loss0}. Doping transfers spectral weight to the Drude sector
  and the intraband plasmon appears (red line - solid for $\Res(\omega_p)=0$ and dashed for $\Res(\omega_p)>0$). The blue dashed curve is Eq.~\eqref{eq:dispfit} with the finite-frequency
  weight taken from the downward zeros of $\chi$.}
  \label{fig:loss50}
\end{figure}

\begin{figure}[!tbp]
  \centering
  \includegraphics[width=0.99\columnwidth]{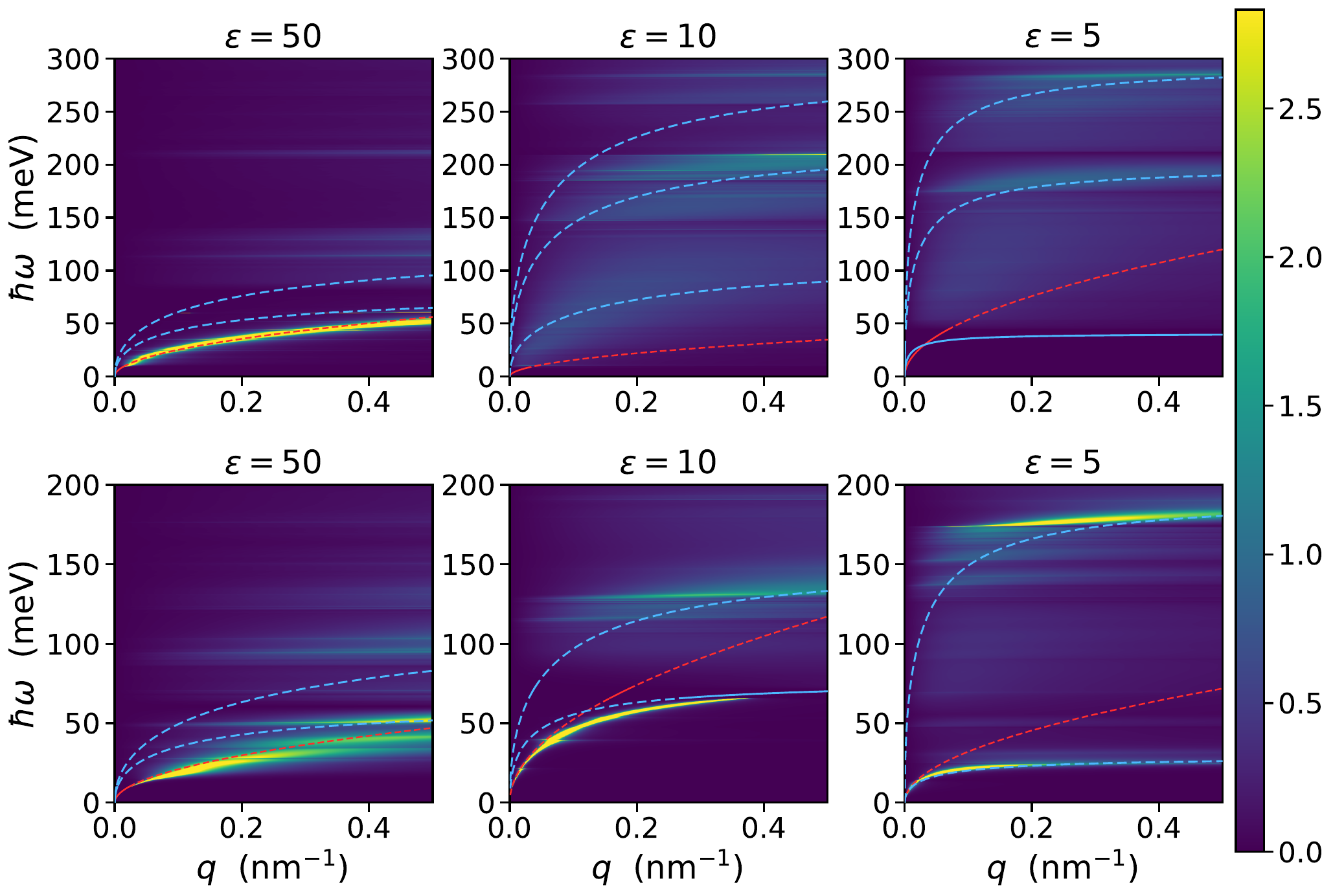}
  \caption{As Fig.~\ref{fig:loss50} at $\mu=100\,\mathrm{meV}$. The
  intraband branch is more developed. Its shift across the $\epsilon$
  columns reflects both the explicit RPA factor $1/\epsilon$ and the
  $\epsilon$-dependent HF Drude weight, while finite $\Res$ controls its
  damping. At $\theta=1.41^\circ$, the low-energy branch lies below
  the absorption onset for $\epsilon=10$ and $5$. Without internal damping,
  its loss contribution is a delta function that is not resolved on the
  finite frequency grid. The red curve gives the Drude approximation.}
  \label{fig:loss100}
\end{figure}

\begin{figure}[!tbp]
  \centering
  \includegraphics[width=0.99\columnwidth]{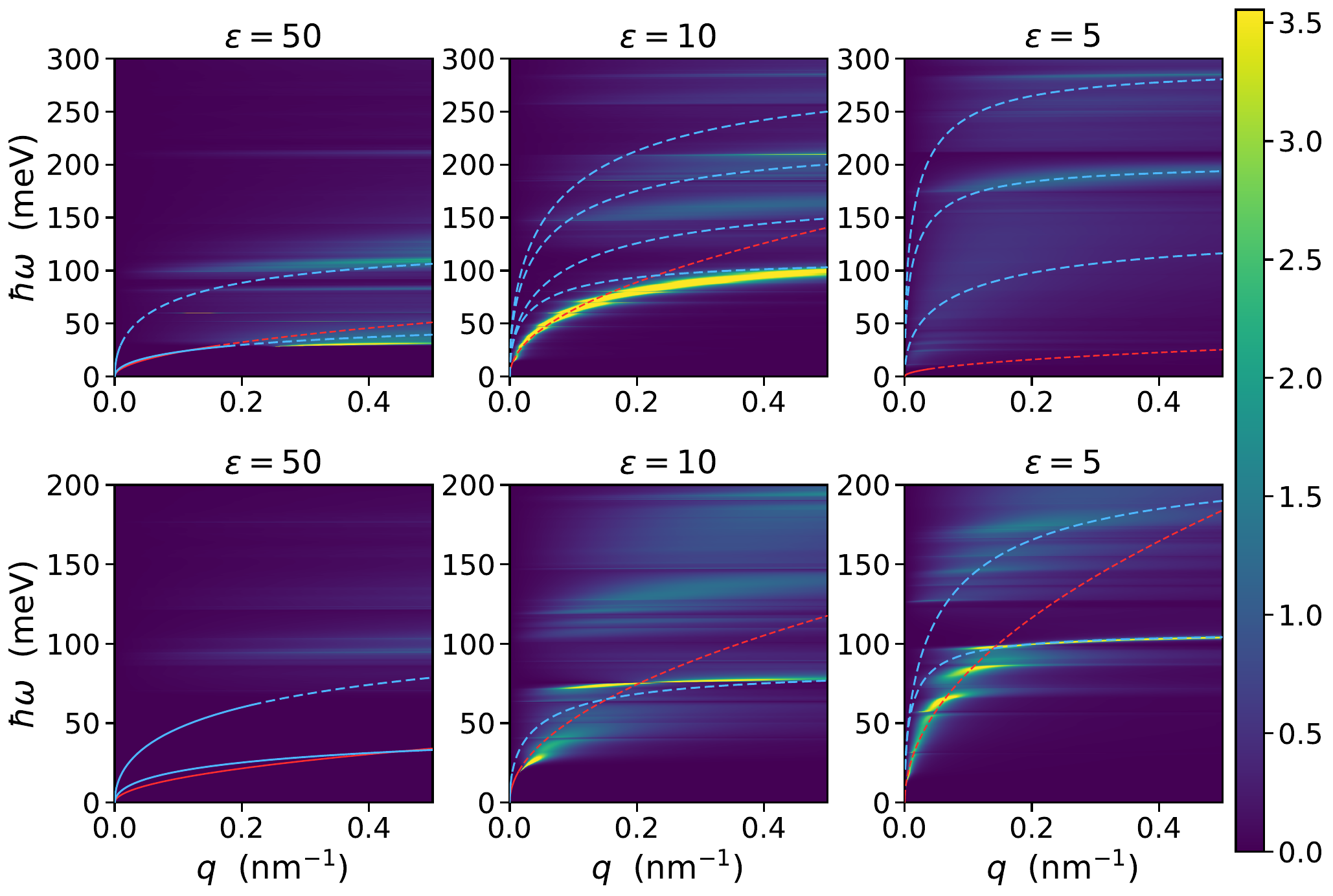}
  \caption{As Fig.~\ref{fig:loss50} at $\mu=150\,\mathrm{meV}$. The branch
  now splits into several segments that run almost horizontally indicating the
  hybridization of the intraband plasmon with the interband transitions.}
  \label{fig:loss150}
\end{figure}

\begin{figure}[!tbp]
  \centering
  \includegraphics[width=0.99\columnwidth]{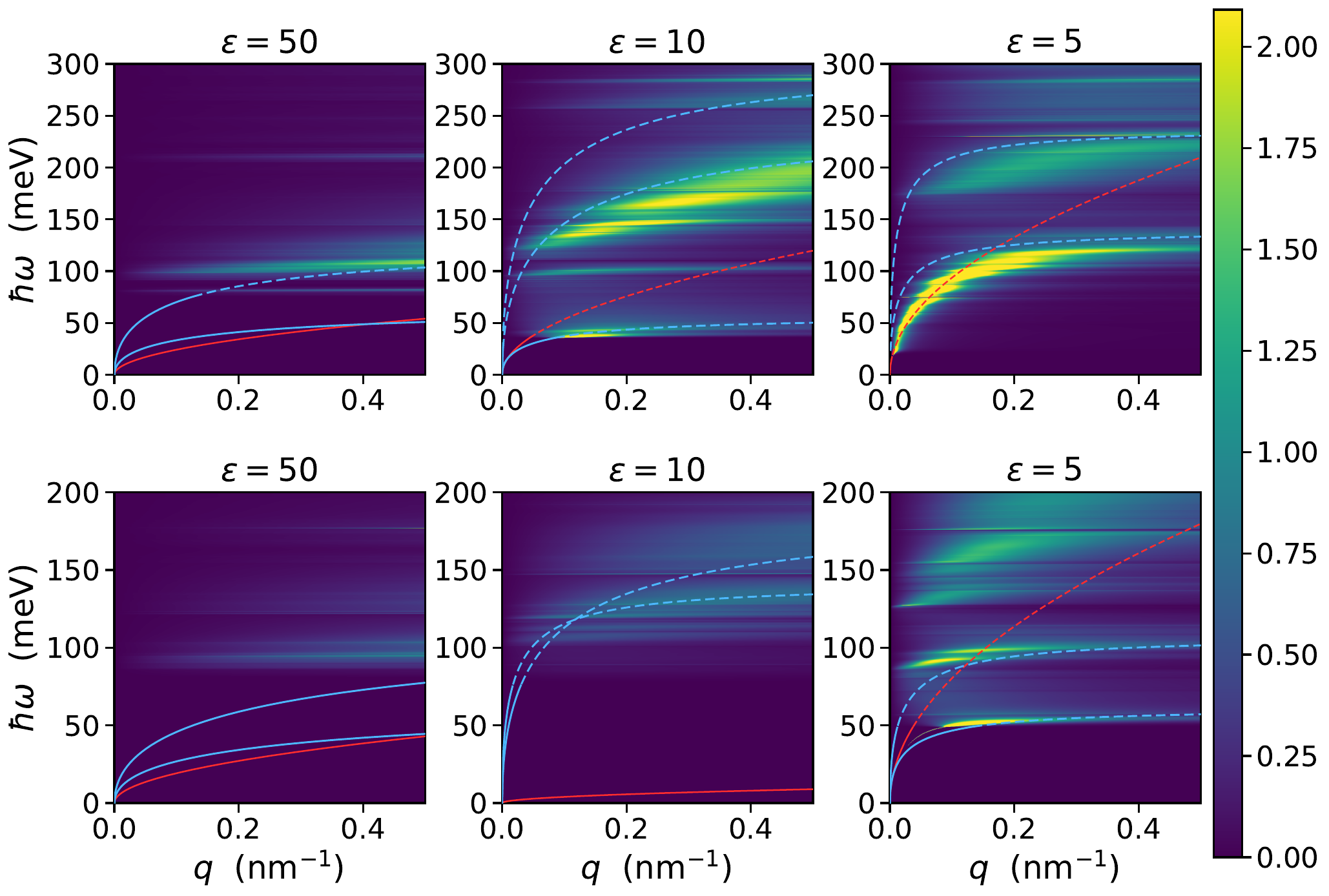}
  \caption{As Fig.~\ref{fig:loss50} at $\mu=200\,\mathrm{meV}$, where the
  hybridization of Fig.~\ref{fig:loss150} is most pronounced. The
  $\theta=1.08^\circ$, $\epsilon=50$ dataset has
$\mu_{\max}=165\,\mathrm{meV}$, therefore cannot reach
  $200\,\mathrm{meV}$ and should not be compared quantitatively with its
  neighbours.}
  \label{fig:loss200}
\end{figure}

\subsection{Finite doping}

Figs.~\ref{fig:loss50}-\ref{fig:loss200} follow the evolution with
chemical potential. The red curve is the
ordinary Drude approximation of Eq.~\eqref{eq:drudeplasmon} with the
Fermi-surface weight $D(\mu)$; it is drawn solid where
$\Res(\omega_p)=0$ and dashed where $\Res(\omega_p)>0$. The blue dashed curves are the finite-frequency tangent approximations
of Eq.~\eqref{eq:dispfit}; their construction and the exceptions to fitting
at a zero are described in Appendix~\ref{app:fitpar}. The red curve gives the small-$q$ Drude reference where that term dominates; the blue one retains the local frequency dependence of $\chi$ and can follow the flattening of a loss ridge.

The coupling between intraband and interband response is visible in
Fig.~\ref{fig:loss150}. In particular, at $\theta=1.08^\circ$ and
$\epsilon=5$, the loss ridges depart from the Drude-only dispersion and
develop nearly horizontal segments. This behavior reflects the frequency-dependent interband contribution to the common dielectric response, which modifies both the collective dispersion and its damping. 
\begin{figure}[!tbp]\centering
\includegraphics[width=0.99\columnwidth]{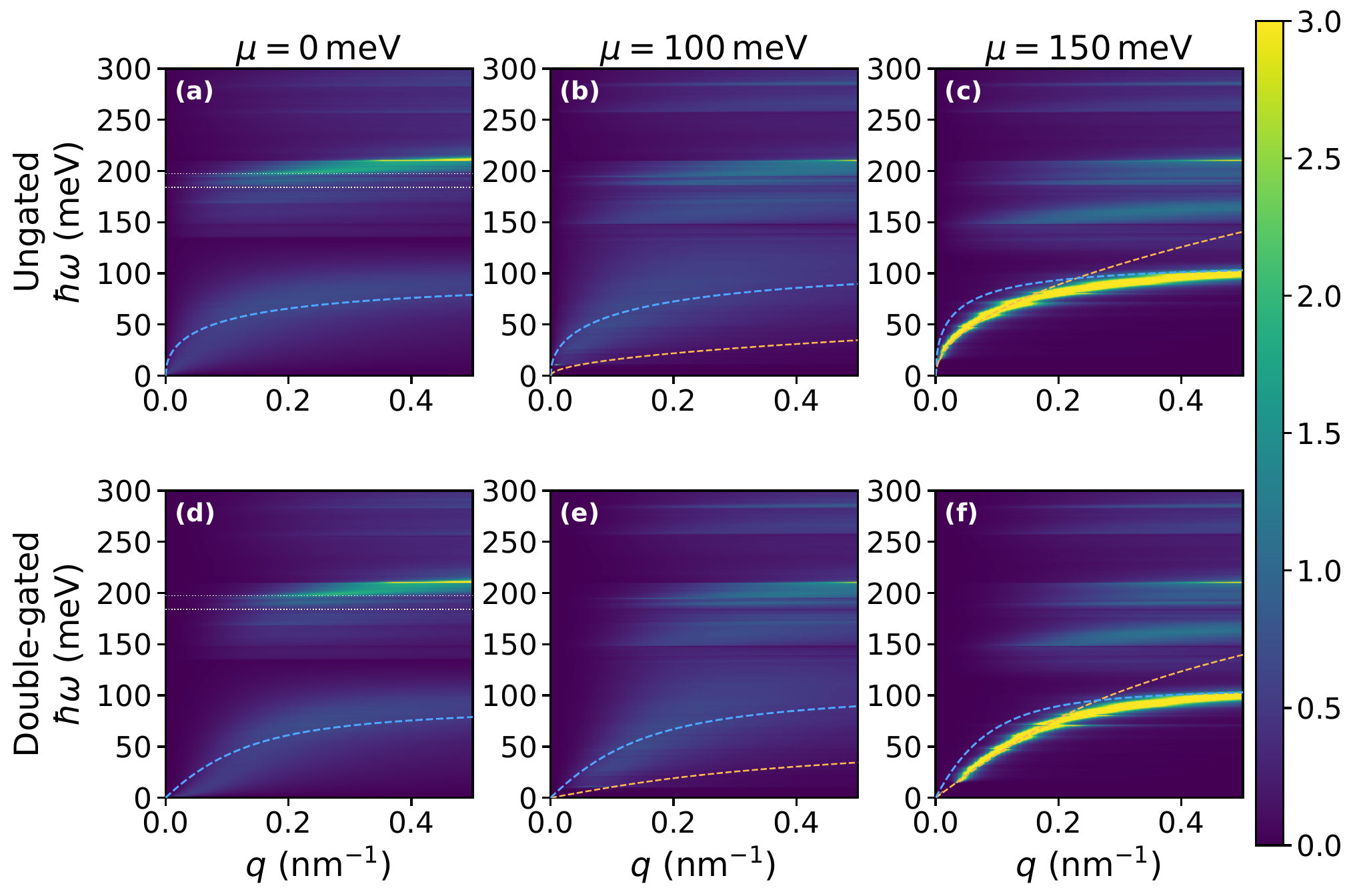}
\caption{Direct comparison of ungated (top) and double-gated (bottom)
loss at $\theta=1.41^\circ$, with $\epsilon=10$ at chemical potentials $\mu=0$, $100$, and $150$~meV. The comparison changes only the RPA propagator, with
$\xi=10$~nm for the lower row.}
\label{fig:kernelcompare}
\end{figure}
\subsection{Gated versus ungated response}
\label{app:gated}
The loss maps shown in Figs. \ref{fig:loss0} - \ref{fig:loss200} are based on Eq. (\ref{eq:eps}), using the ungated propagator. For a sheet midway between two metallic gates, the interaction becomes
\begin{equation}
 V_{\rm g}(q)=\frac{e^2}{2\varepsilon_0\epsilon_{\rm RPA} q}G(q),\qquad
 G(q)=\tanh(q\xi/2).
 \label{eq:vgate}
\end{equation}
Writing $\Lambda_{\rm g}=q^2V_{\rm g}/e^2=\Lambda_{\rm u}G(q)$, all
response formulae carry over by replacing $\Lambda_{\rm u}$ by
$\Lambda_{\rm g}$. For a Drude response, the $\sqrt{q}$ dispersion
becomes linear at small $q$, with
\begin{equation}
 \omega_{p,\rm g}\simeq v_s q,\qquad
 v_s=\sqrt{\frac{D\xi}{4\varepsilon_0\epsilon_{\rm RPA}}}\;.
 \label{eq:acoustic}
\end{equation}
At the same physical momentum, the Drude frequencies thus have the ratio
$\omega_{p,\rm g}/\omega_{p,\rm u}=\sqrt{G(q)}$.

The finite-frequency zero and slope remain unchanged. The tangent
construction does not establish an acoustic neutral mode as $q\to0$. Only the crossover scale from the Drude to interband-plasmon defined by $\Lambda(q_*)\bar\sigma=\bar\omega$ changes. E.g., for the first neutral tangent at $1.41^\circ$, $\epsilon=10$, the crossover moves from $q_*=0.14$ to $q_*=0.19$~nm$^{-1}$.

Even though the Figs. \ref{fig:loss0} - \ref{fig:loss200} use the ungated geometry, they are closely related to the gated one due to the following relation:
\begin{equation}
 S_{\rm gated}(q,\omega)=S_{\rm ungated}\bigl(q\tanh(q\xi/2),\omega\bigr).
 \label{eq:kernelmapping}
\end{equation}
The above relation is exact within the local approximation and metallic gates thus move a given spectral feature to a larger physical momentum. They
do not remove the coupling between intraband and interband currents and at matching effective momentum, the energy line cuts, linewidths, and
quality factors are identical. At the same physical momentum, though, they usually 
differ. In Fig. \ref{fig:kernelcompare}, we compare the loss function of an ungated and gated Coulomb propagator for chemical potentials $\mu=0,100,150$~meV.

\begin{figure}[!tbp]\centering
  \includegraphics[width=0.99\columnwidth]{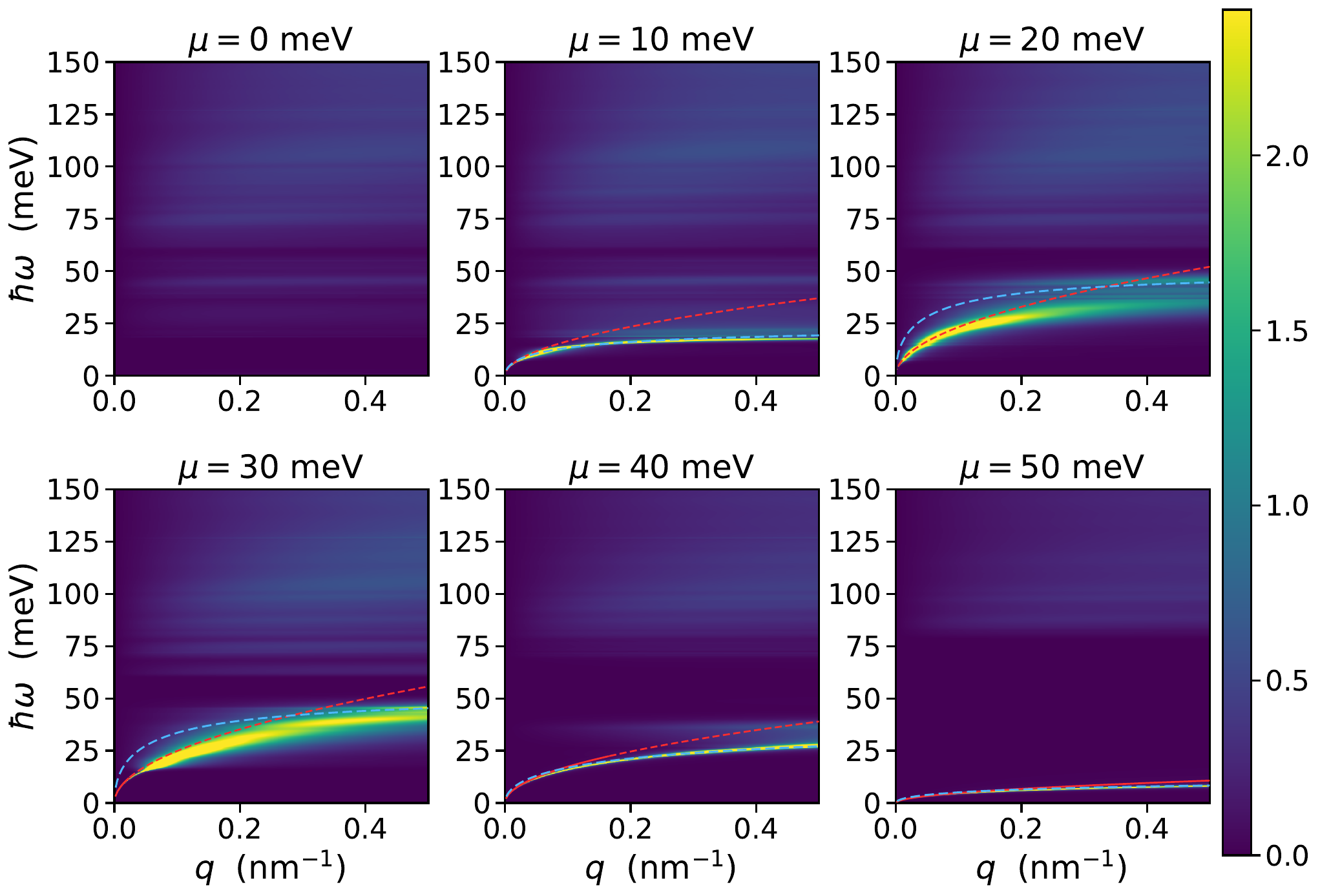}
  \caption{Loss function $S(q,\omega)=-\mathrm{Im}\,\varepsilon^{-1}$ of the
  valley-polarized (VP) solution at $\epsilon=20$, for six chemical potentials $\mu=0,10,20,30,40,50$meV.
  The red curve is the intraband plasmon of Eq.~\eqref{eq:drudeplasmon} (solid for $\Res(\omega_p)=0$, dashed for $\Res(\omega_p)>0$). The blue dashed curve is the finite-frequency construction
  Eq.~\eqref{eq:dispfit}, with $\chi=\omega\,\Ims$ linearised at its first
  zero with negative slope - except at $\mu=40$~meV, where the branch
  saturates far below that zero and $\chi$ is linearised at the branch
  instead.}
  \label{fig:sbdisp20}
\end{figure}
\begin{figure}[!tbp]\centering
  \includegraphics[width=0.99\columnwidth]{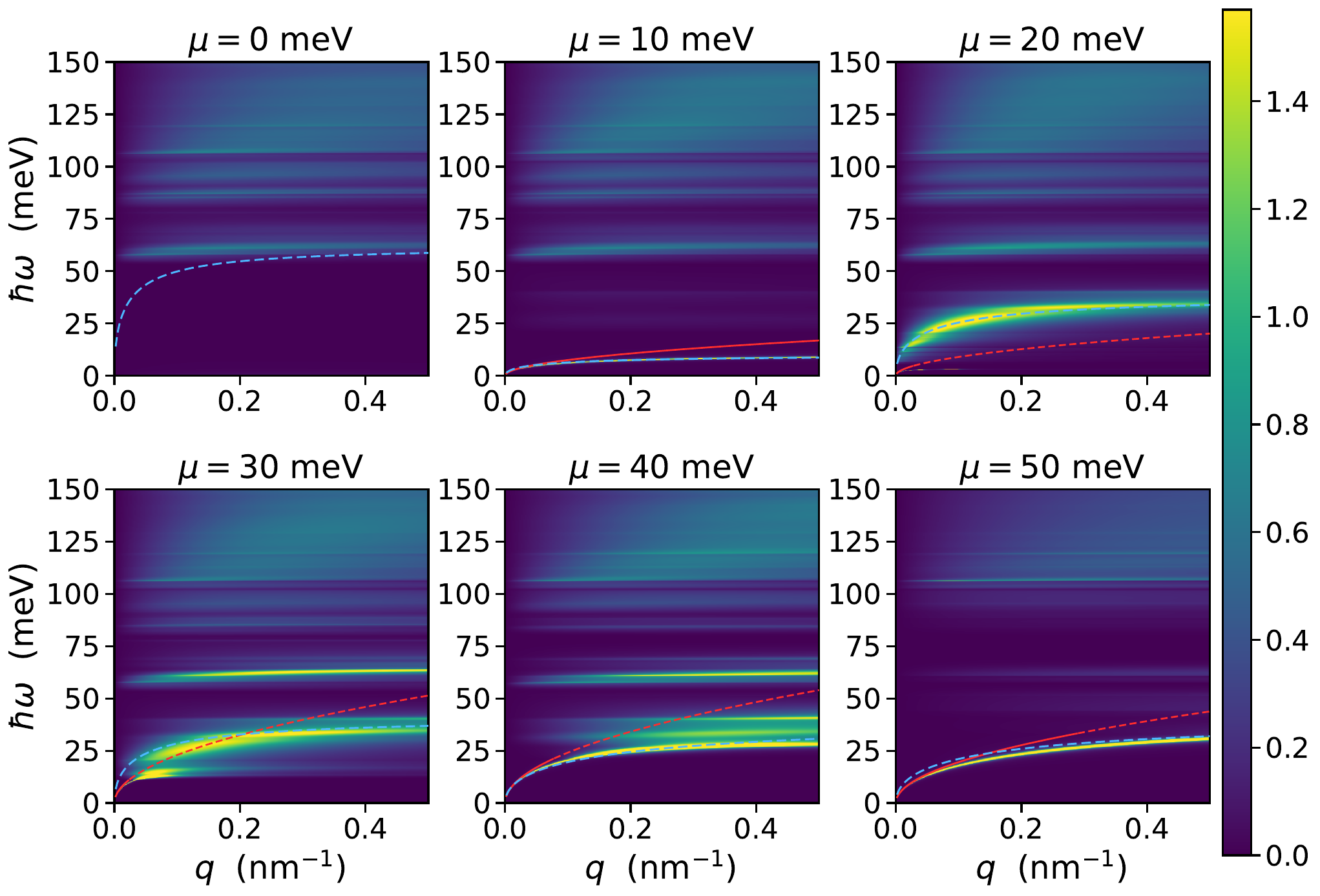}
  \caption{As Fig.~\ref{fig:sbdisp20} for the intervalley-coherent (IVC)
  solution at $\epsilon=15$. The $\mu=40$~meV tangent is also anchored at the branch, as specified in Table~\ref{tab:fitparsb}. The bright, dispersionless feature near $60$ meV
  of the $\mu=0$ panel, and its evolution with doping are examined in Appendix~\ref{sec:linewidths}. The narrow
  resonance persists near $61$~meV through the intermediate fillings shown.}
  \label{fig:sbdisp15}
\end{figure}

\begin{figure}[!tbp]\centering
  \includegraphics[width=0.99\columnwidth]{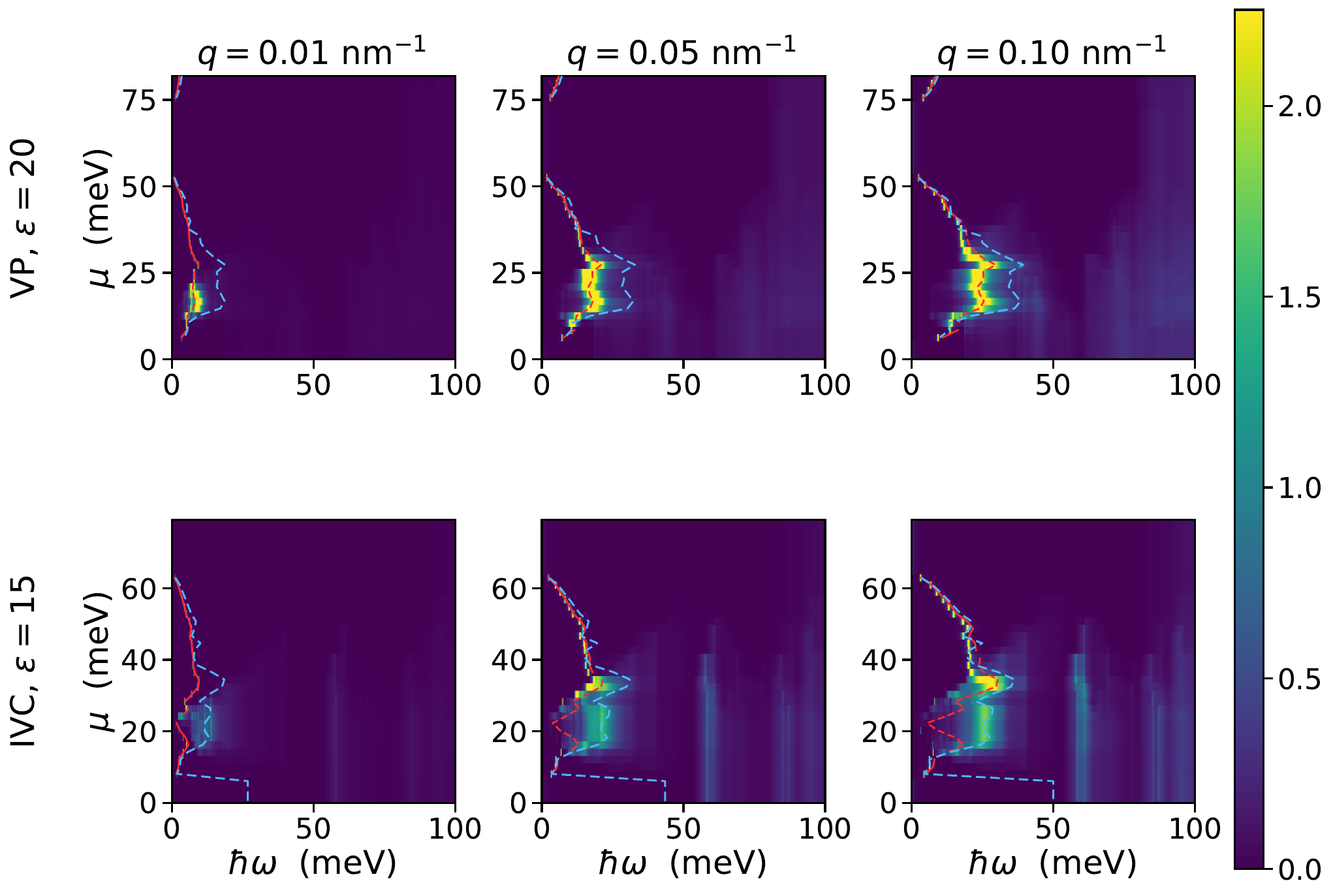}
  \caption{Loss function in the $(\omega,\mu)$ plane at three fixed
  wavevectors, for the valley-polarized (VP) solution at $\epsilon=20$ (top) and
  the intervalley-coherent (IVC) one at $\epsilon=15$ (bottom). The red curve is the Drude approximation; the blue curve is the finite-frequency tangent approximation.}
  \label{fig:sbfixedq}
\end{figure}
\subsection{Dynamic response of the symmetry-broken states}

We finally discuss the loss function of the two symmetry-broken solutions with
the same RPA construction. The valley-polarized (VP) phase is energetically most stable at $\epsilon=20$, whereas the intervalley-coherent (IVC) phase is energetically most stable at $\epsilon=15$. The loss-function differs for the two different phases - mainly not due to the different RPA screening, but due to the different optical input shown in Fig. \ref{fig:sbre}.  

The red curves show the Drude approximation, with the same absorption
criterion for solid and dashed lines as above; the blue dashed curves
show the finite-frequency tangent approximation. Neither reference curve
alone establishes a pole of the full dielectric response. 

Figures~\ref{fig:sbdisp20} and \ref{fig:sbdisp15} show $S(q,\omega)$ at six
chemical potentials between $\mu=0$ and $50$ meV. Where a Fermi surface
is present, the intraband branch follows Eq.~\eqref{eq:drudeplasmon} at
small $q$ and then falls below it as the interband contribution to
$\Ims$ becomes important.  

The VP solution has the larger Fermi-surface weight and a pronounced
intraband branch. The IVC response also contains a narrow screened
interband resonance. For the peaks at $\mu=0$ and $\mu\simeq45$~meV 
examined at fixed $q$ in Appendix~\ref{sec:linewidths}, neither propagator
produces a nearby zero of $\mathrm{Re}\,\varepsilon$; these peaks are
therefore not identified as weakly damped plasmons.

Where the Drude weight vanishes due to the shell-structure of TBG, 
there is no red curve at all, which is the case at
$\mu=0$ and again, for the VP solution, throughout
$54\lesssim\mu\lesssim74$ meV (the gap to the remote bands).  
The weight is largest near $\mu\simeq30$ meV,
$D\sim20(e/\hbar)^2$meV, and it is there that the plasmon
is brightest and disperses most.

Figure~\ref{fig:sbfixedq} compares the two phases at three fixed
wavevectors over the full chemical-potential range. The red and blue
curves retain the same meaning as in the dispersion maps. At finite
doping the VP response is predominantly Drude-like, whereas IVC retains
a strong interband-related loss feature.

\section{Conclusions}
\label{sec:concl}
We have followed the Coulomb renormalization of twisted bilayer graphene
from the static response through the optical conductivity to the RPA loss
function, for the symmetric mean-field solutions at $\theta=1.41^\circ$
and $1.08^\circ$ and for the two competing symmetry-broken states.

Exchange acts on the static quantities in the way one expects from a
flattened band that is being widened: it pushes the flat-band van Hove
singularities apart, moves the remote bands out, and raises the Drude
weight by more than an order of magnitude at the smaller angle.
Because the same interaction also enters the RPA screening explicitly,
the loss maps are not a screening sweep at fixed conductivity.
Equation~\eqref{eq:plasmonEpsilonRatio} separates these two effects;
the usual $\epsilon^{-1/2}$ scaling applies only at fixed Drude weight.

Interband transitions between the flat and remote bands give pronounced,
nearly horizontal structures that persist at finite doping. A local
linearization of the reactive response describes portions of these
ridges, but its intercept is not the true Drude weight. The screened
loss can lie above the optical transition because the induced
longitudinal field adds to the restoring force. Comparing ungated
and gated propagators at identical conductivity shows that, within the local approximation, metallic gates only remap the momentum axis, Eq.~\eqref{eq:kernelmapping}, and leave the mixing of intraband and interband spectral weight unchanged.

The IVC phase has a more concentrated DOS and optical spectrum than the
VP phase. At finite doping, VP has a broader, predominantly Drude-like
loss response, whereas IVC retains a narrow screened interband resonance.
For the IVC peaks examined in Appendix~\ref{sec:linewidths}, no nearby
real dielectric zero is found. Their narrowing with changing chemical
potential therefore does not establish an increased collective lifetime. Electron--hole ladder (excitonic) corrections beyond the RPA, not included here, may shift or sharpen this narrow line. These
differences provide optical distinctions between the two calculated
states, within the local response and screening choices used here.

\section{Data and Code availability}
All code used for raw data generation is openly available on Zenodo at https://zenodo.org/records/17368106 \cite{Stauber25}.

\section{AI disclosure.}
Codex (OpenAI) and Claude (Anthropic) assisted with drafting and editing, analytical checks, literature searches, and plotting code. The authors defined the scientific problem and approach, reviewed and edited the AI-assisted material, and take full responsibility for the manuscript, calculations, and references.

\section{Acknowledgements}
The work was supported by grants PID2023-146461NB-I00 funded by Ministerio de Ciencia, Innovación y Universidades, the CSIC Research Platform on Quantum Technologies PTI-001 and the Severo Ochoa Centres of Excellence program through Grant CEX2024-001445-S. Access to the computational resources of CESGA (Centro de Supercomputación de Galicia) is also gratefully acknowledged.

\appendix
\section{Birefringence of the nematic state}
\label{sec:biref}

\begin{figure}[!tbp]\centering
  \includegraphics[width=0.48\columnwidth]{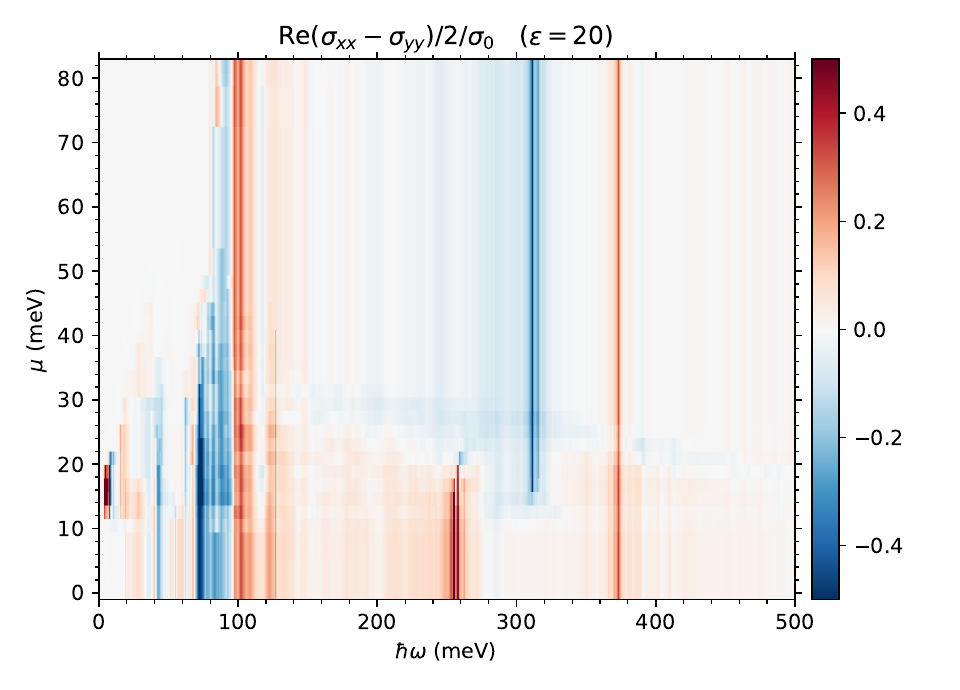}\hfill
  \includegraphics[width=0.48\columnwidth]{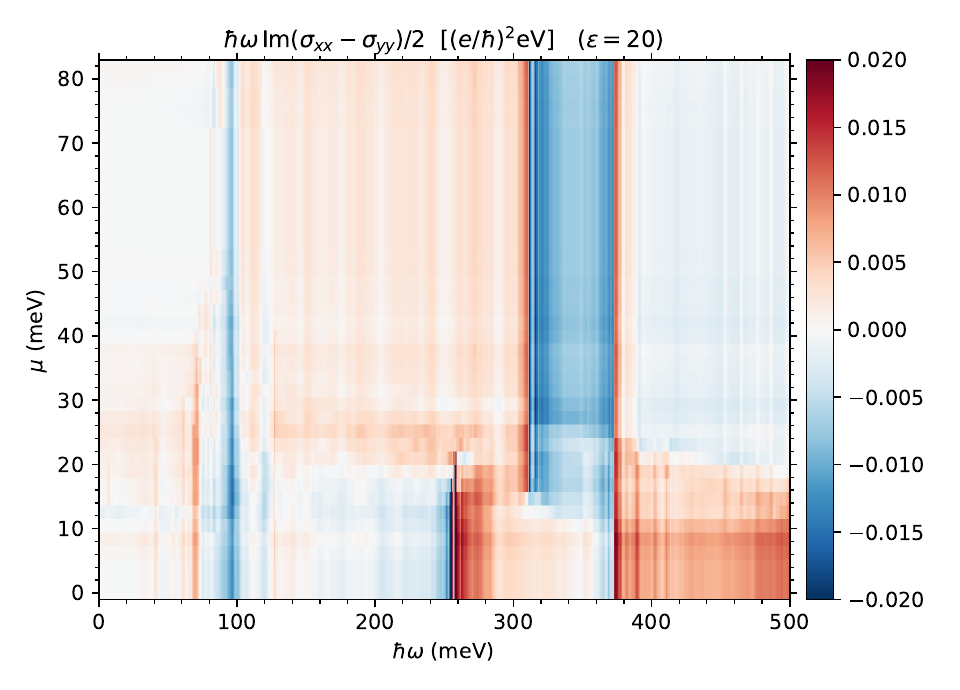}\hfill
  \caption{Anisotropic part of the conductivity of the nematic
  valley-polarized solution at $\epsilon=20$. Left: the dissipative part
  ${\rm Re}\,\sig_D=({\rm Re}\,\sig_{xx}-{\rm Re}\,\sig_{yy})/2$
  in units of $\sigzero$, which changes sign with frequency and filling.
  Right: the reactive part $\omega\,{\rm Im}\,\sig_D$ in units of
  $(e/\hbar)^2$eV. Both panels show the full frequency range.}
  \label{fig:sbdif}
\end{figure}

The valley-polarized (VP) solution is nematic, so its conductivity tensor is no
longer isotropic in the moir\'e plane and $\sig_{xx}\neq\sig_{yy}$, in general. The intervalley coherent (IVC) solution has $\sig_{xx}=\sig_{yy}$, such that we will only discuss the VP nematic phase, shown in Fig.~\ref{fig:sbdif}.

The anisotropy encoded in the difference $\sig_D=(\sig_{xx}-\sig_{yy})/2$ is not a small correction. Its dissipative part reaches ${\rm Re}\,\sig_D=1.7\,\sigzero$, comparable to the universal value $2\sigzero$ of unpatterned bilayer graphene,  and it changes sign as a function of both frequency and filling. These sign changes interchange the more strongly absorbing $x$ and $y$ directions. The birefringence is instead determined by the reactive anisotropy.  The reactive part carries an
anisotropic Drude weight $D_D$ of up to
$2.1(e/\hbar)^2$meV, about a tenth of $D$ itself.

\begin{figure}[!tbp]\centering
  \includegraphics[width=0.99\columnwidth]{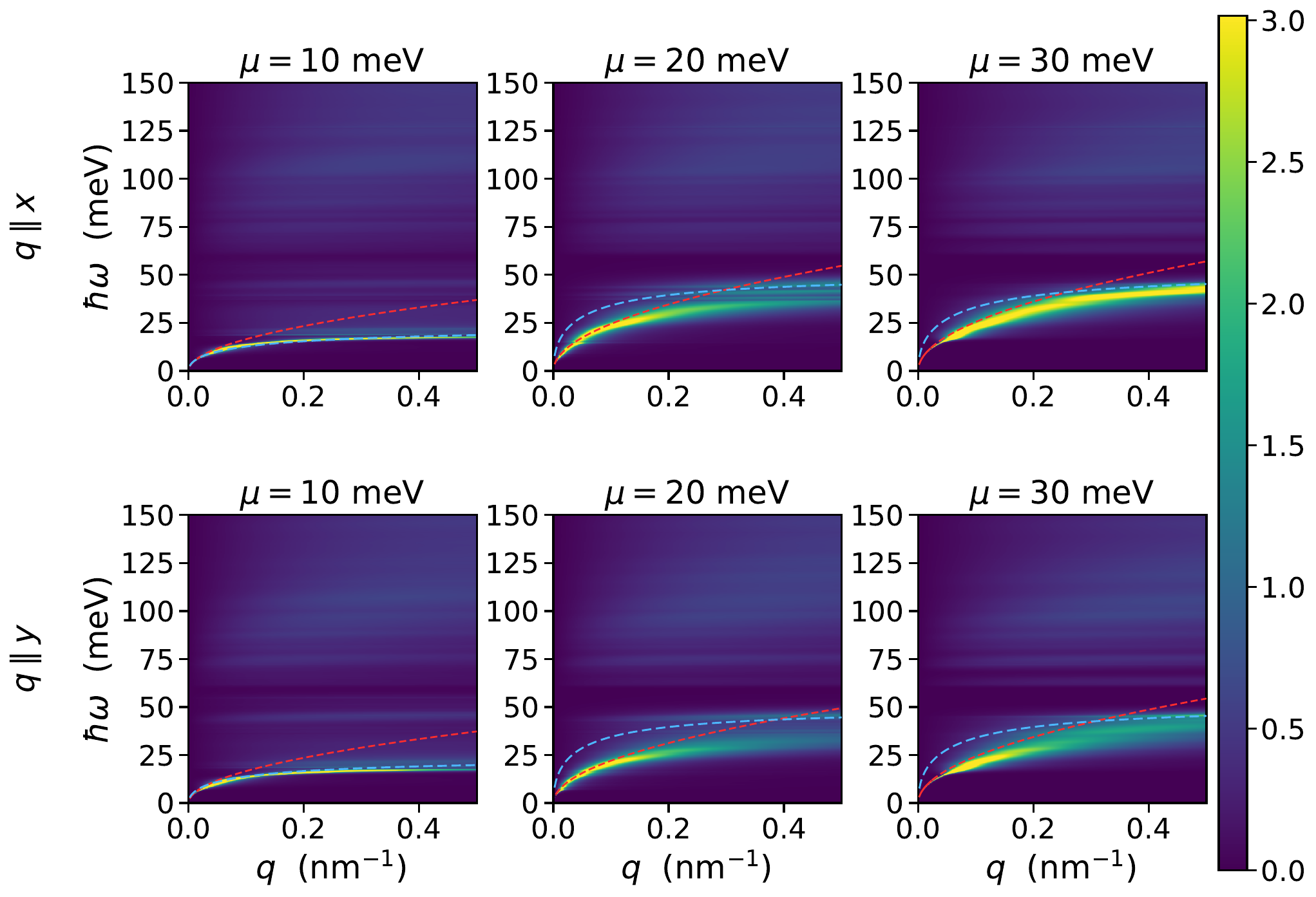}
  \caption{Anisotropy of the loss function for the valley-polarized solution at $\epsilon=20$: the upper row
  uses $\sig_{xx}$ ($\mathbf q\parallel x$), the lower row
  $\sig_{yy}$ ($\mathbf q\parallel y$), with the Drude weight
  split in the same way in Eq.~\eqref{eq:drudeplasmon}. Colors and line styles
  as in Fig.~\ref{fig:sbdisp20}.}
  \label{fig:sbdispaniso}
\end{figure}

Two consequences follow.  In a transmission experiment
the linear dichroism is $\propto{\rm Re}\,\sig_D$ and the birefringence
$\propto{\rm Im}\,\sig_D$, with relative magnitudes that depend on frequency and filling. The ratio of order $10\%$ quoted above refers to the Drude weights.
In a momentum-resolved loss measurement the same quantity splits the plasmon
between $\mathbf q\parallel x$ and $\mathbf q\parallel y$, since the
dispersion is set by $\sig_{xx}$ or $\sig_{yy}$ separately, shown in
Fig.~\ref{fig:sbdispaniso}.

\section{Density of states and van Hove transitions}
\label{sec:dosvhs}

\begin{figure}[!tbp]
  \centering
  \includegraphics[width=0.99\columnwidth]{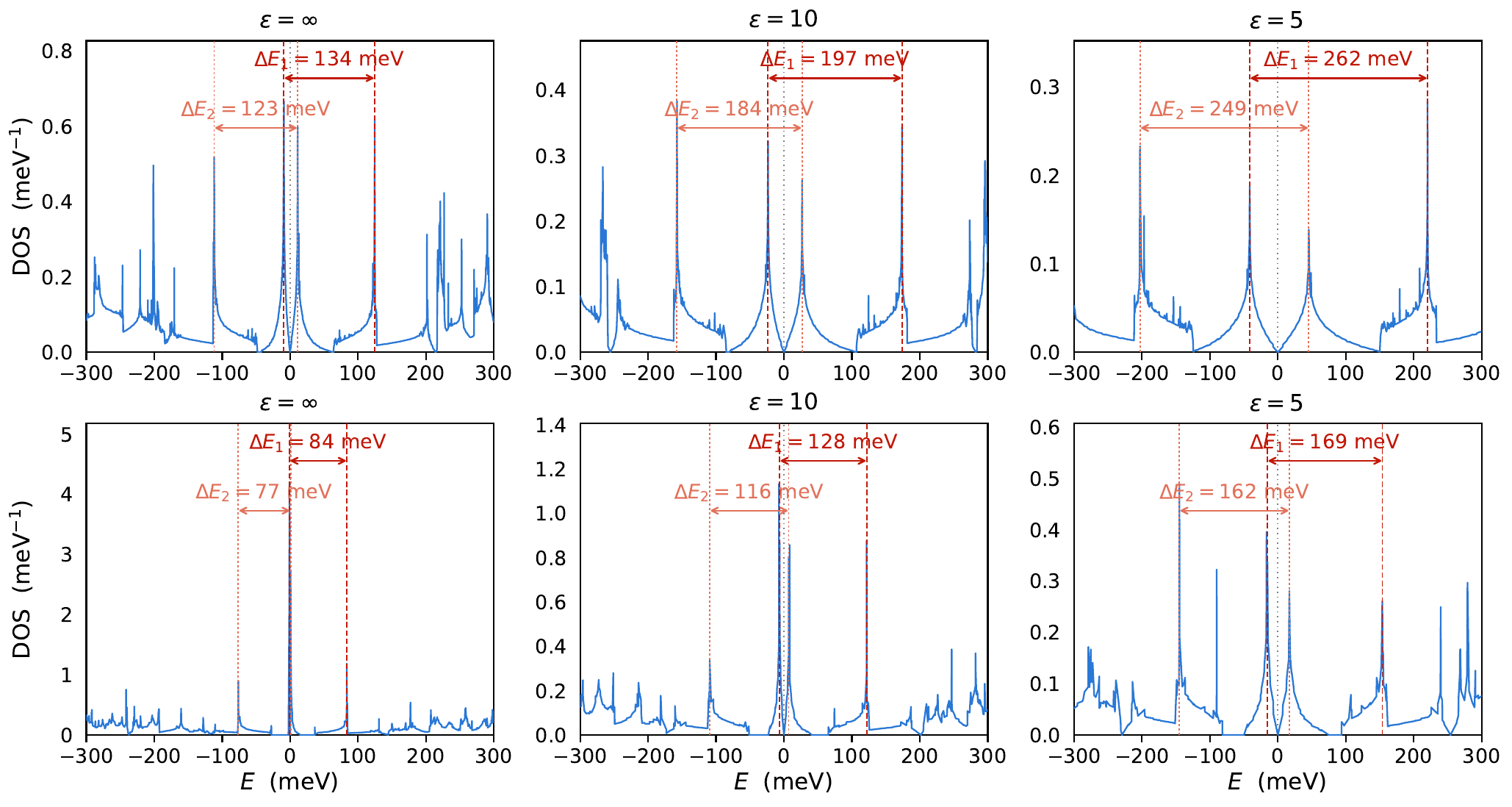}
  \caption{Density of states of the symmetric solutions. Rows:
  $\theta=1.41^\circ$ (top) and $1.08^\circ$ (bottom); columns:
  $\epsilon=\infty$ (left), $10$ (center), $5$ (right). The dark red long-dashed lines mark $\Delta E_1$, the energy between the flat-valence-band van Hove singularity $E_{v1}$ and the remote conduction spike $E_{c2}$. The light red short-dashed lines mark $\Delta E_2=E_{c1}-E_{v2}$.}
  \label{fig:dosgaps}
\end{figure}

Fig.~\ref{fig:dosgaps} shows the density of states of the symmetric
Hartree-Fock solutions at $\mu=0$ for both twist angles and the three interaction
strengths, on the same energy window as the loss maps.  In every panel the
two spikes around $\mu=0$ are the van Hove singularities of
the flat bands, at $E_{v1}$ and $E_{c1}$, and the next prominent spike on
either side is the van Hove singularity of the first remote band, at $E_{v2}$
and $E_{c2}$. The resulting energies and the transitions $\Delta E_1$ and $\Delta E_2$ of Eq.~\eqref{eq:dEdos} are listed in Table~\ref{tab:dosgaps}.

Both transitions grow strongly with the interaction, because the exchange
field pushes the flat bands apart and the remote bands out: at
$\theta=1.41^\circ$, $\Delta E_1$ moves from $134$ meV at $\epsilon=\infty$ to
$197$ meV at $\epsilon=10$ and $262$ meV at $\epsilon=5$, and at
$\theta=1.08^\circ$ from $84$ to $128$ and $169$ meV.  The smaller angle lies
deeper in the flat-band regime and its transitions are roughly two thirds
of the $1.41^\circ$ ones, which is why the loss maps of the two rows are drawn
on different energy scales.

\begin{table}[!tbp]
\caption{Interband transitions of the density of states,
Eq.~\eqref{eq:dEdos}, as marked in Fig.~\ref{fig:dosgaps}.  $E_{v1},E_{c1}$
are the flat-band van Hove singularities adjacent to neutrality and
$E_{v2},E_{c2}$ those of the first remote bands.  All entries in meV.}
\label{tab:dosgaps}
\centering\small
\setlength{\tabcolsep}{3pt}
\begin{tabular}{llrrrrrr}
\toprule
$\theta$ & $\epsilon$ & $E_{v1}$ & $E_{v2}$ & $E_{c1}$ & $E_{c2}$
         & $\Delta E_1$ & $\Delta E_2$ \\
\midrule
$1.41^\circ$ & $\infty$ & $-9.1$  & $-111.7$ & $11.2$ & $124.5$ & $133.6$ & $122.9$ \\
             & $10$     & $-23.4$ & $-157.5$ & $26.7$ & $173.9$ & $197.3$ & $184.2$ \\
             & $5$      & $-41.4$ & $-202.9$ & $45.6$ & $220.4$ & $261.8$ & $248.5$ \\
$1.08^\circ$ & $\infty$ & $-0.9$  & $-76.2$  & $0.8$  & $83.5$  & $84.4$  & $77.0$  \\
             & $10$     & $-6.4$  & $-109.3$ & $7.0$  & $121.7$ & $128.1$ & $116.3$ \\
             & $5$      & $-15.3$ & $-144.9$ & $17.0$ & $153.8$ & $169.1$ & $161.9$ \\
\bottomrule
\end{tabular}
\end{table}

\begin{figure}[!tbp]\centering
\includegraphics[width=0.99\columnwidth]{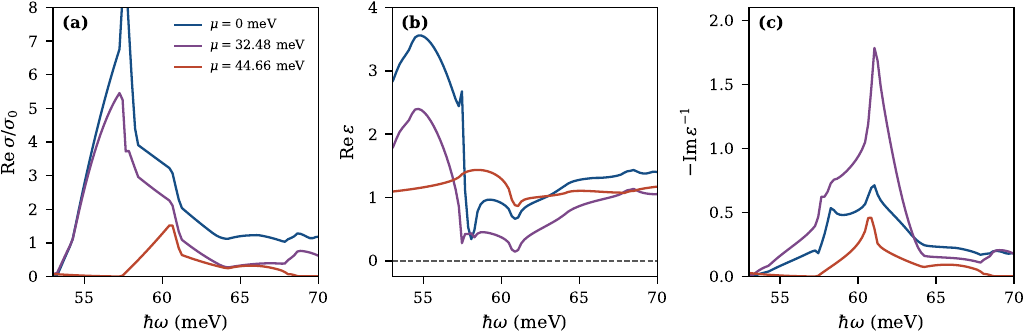}
\caption{IVC spectra at fixed $q=0.2$~nm$^{-1}$ and $\epsilon=15$, with
double gates separated by $10$~nm. (a) Absorption, (b) real dielectric
function, and (c) loss for the indicated chemical potentials. }
\label{fig:peakdiagnostic}
\end{figure}

\section{Loss-peak sharpness and collective-mode linewidth for the IVC-phase}
\label{sec:linewidths}
Here, we discuss the interband resonance of the IVC-phase ($\epsilon=15$) and the change in intensity as function of the doping $\mu$. We select the largest loss
maximum in $50<\hbar\omega<80$~meV at $q=0.2$~nm$^{-1}$ and define
\begin{equation}
 Q_{\rm peak}=\frac{\omega_{\rm peak}}{\Delta\omega_{\rm FWHM}}.
 \label{eq:Qpeak}
\end{equation}
To interpret this spectral width as a collective-mode linewidth requires a weakly damped dielectric zero. Writing $\varepsilon=\varepsilon_1+i\varepsilon_2$ and linearizing about
a real zero $\omega_p$ of $\varepsilon_1$ gives
\begin{equation}
 \Delta\omega\simeq
 \frac{2\varepsilon_2(q,\omega_p)}{|\partial_\omega\varepsilon_1(q,\omega_p)|},
 \qquad Q_{\rm mode}\simeq\frac{\omega_p}{\Delta\omega},
 \label{eq:modewidth}
\end{equation}
provided the dissipative part varies slowly across the resonance.

For the ungated IVC response, increasing $\mu$ from $0$ to $44.7$~meV
raises $Q_{\rm peak}$ from $11.1$ to $37.9$. The double-gated values are
$11.5$ and $36.5$; Fig.~\ref{fig:peakdiagnostic} shows the corresponding
gated spectra. In the same energy interval, the minimum of
$\varepsilon_1$ changes from $0.13$ to $0.82$ without gates, and from
$0.34$ to $0.87$ with gates. Thus neither geometry has a real dielectric
zero near these peaks, and Eq.~\eqref{eq:modewidth} does not assign them
a collective lifetime. Still, doping reshapes the interband absorption and its
reactive background, producing a narrower loss feature in both cases.

\section{Numerical parameters and fit results}
\label{app:fitpar}
The same automatic zero-finding procedure is used for all six symmetric datasets, with the exceptions specified below. The reactive spectral weight $\chi=\omega\,\mathrm{Im}\,\sigma$ is smoothed over $4$~meV, every downward crossing is located, and at each one the \emph{unsmoothed} $\chi$ is fitted by Eq.~\eqref{eq:chilin}
over $\pm5$ meV.  A crossing is kept only if the fit returns
$\bar\sigma>0$, i.e., a genuine negative slope, and if
the smoothed $\chi$ is decreasing over at least $70\%$ of the window
$\hbar\bar\omega\pm12$ meV. This second (continuity) requirement is what
separates a real descent through zero from an oscillation that merely touches
$\chi=0$. Two zeros less than $10$ meV apart describe
the same descent and are merged, the steeper being kept.  With this rule the
$\theta=1.41^\circ$ data at $\mu=100$ meV, e.g., have their two lowest retained anchors
 at $117$meV and $224$meV for $\epsilon=10$ and at $41$meV and $199$meV for $\epsilon=5$.

For the finite-doping $\epsilon=50$ datasets, however, the only
persistent high-energy feature is a single interband line whose position
barely moves with filling, and $\chi$ does not always cross zero there; the
anchor is therefore placed at a fixed energy, $110$ meV at $1.41^\circ$ and
$90$ meV at $1.08^\circ$, by taking the maximum of $\chi$ within $\pm20$ meV
of it and fitting the descending side.  

\begin{figure}[!tbp]
  \centering
  \includegraphics[width=0.99\columnwidth]{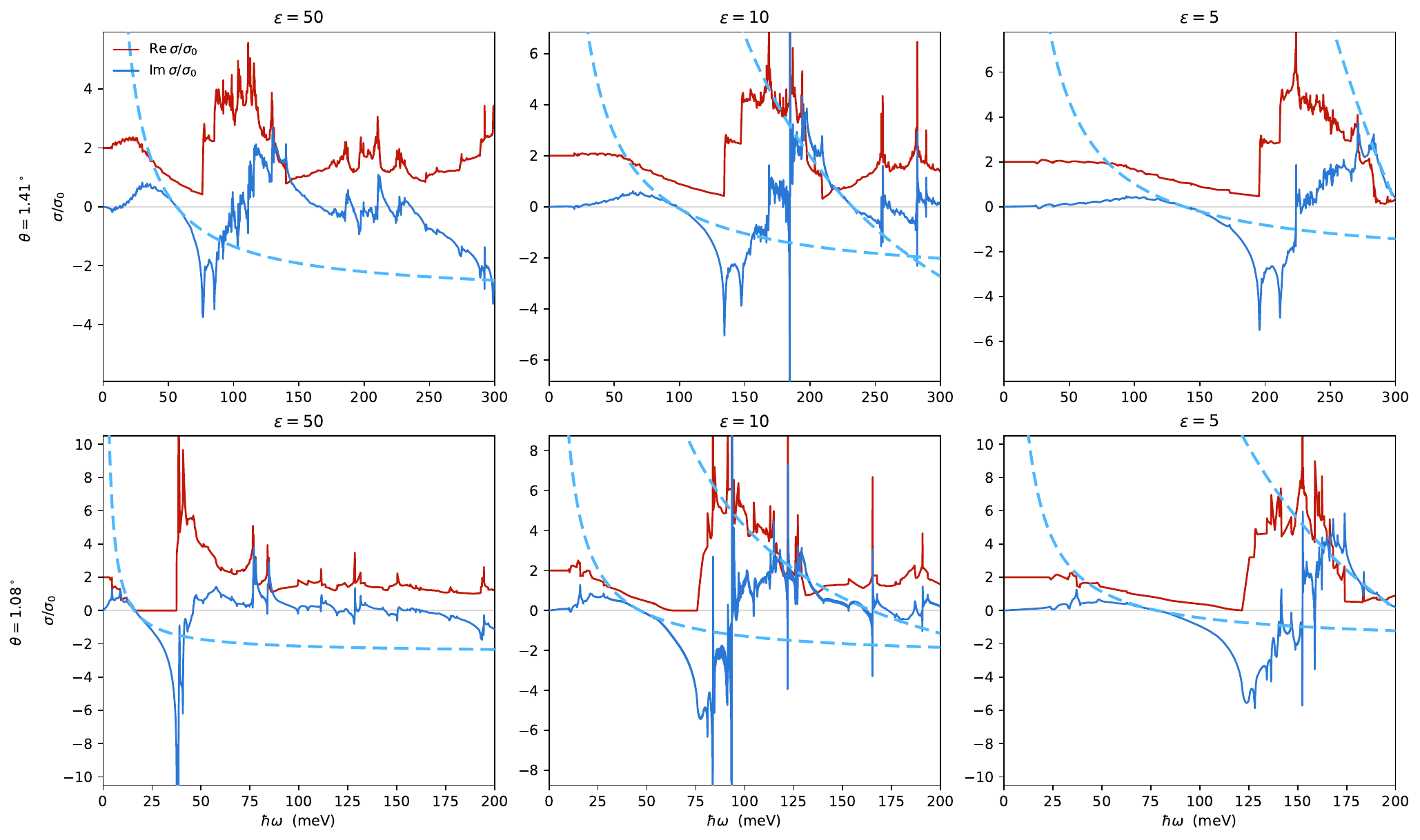}
  \caption{The fits of Fig.~\ref{fig:loss0} with the same rows and columns. Both parts of the optical
  conductivity at $\mu=0$ are shown in units of $\sigzero$: $\Ims$
  (blue), with $\Ims/\sigma_0=\chi/(\omega\sigma_0)$, and
  its dissipative partner $\Res/\sigzero$ (red). The light blue dashed lines,
  in the same color code as the fits of Fig.~\ref{fig:loss0}, are the
  linear models $\chi=\bar\sigma(\bar\omega-\omega)$ in the same
  units, $\bar\sigma(\bar\omega-\omega)/(\omega\sigma_0)$. Each fit crosses
  zero at $\hbar\bar\omega$ and diverges as
  $\bar\sigma\bar\omega/(\omega\sigma_0)$ at small frequency. The first neutral zeros occur within the reduced low-energy absorption plateau; higher zeros follow interband features. A zero of $\Ims$ alone does not ensure small $\Res$, and several neutral branches remain substantially damped.}
  \label{fig:loss0fits}
\end{figure}

Every blue dashed curve in the main paper follows from Eq.~\eqref{eq:dispfit}
with the two parameters of the linearization
$\chi(\omega)=\bar\sigma(\bar\omega-\omega)$,
Eq.~\eqref{eq:chilin}, namely the zero $\hbar\bar\omega$ of the linear
fit and its negative slope $\bar\sigma$, in units of $\sigzero=e^2/4\hbar$.
For the descending-side fits described above, the fitted zero need not
coincide with a zero of the full reactive response. The fit parameters are
collected below for all datasets, together with the numerical parameters of
the calculation (Table~\ref{tab:params}) and the interband transitions of the
density of states (Table~\ref{tab:dosgaps}).  Figure~\ref{fig:loss0fits} shows
the fits themselves, from which the entries of Table~\ref{tab:zeros} are
read off.

At charge neutrality
(Table~\ref{tab:zeros}) the slope at the first zero is
$\bar\sigma=2.0$-$3.1\,\sigzero$ for every angle and every interaction
strength, i.e.\ of the order of the universal conductivity $2\sigzero$.
The higher zeros, which carry the interband branches, are much steeper,
$6$-$41\,\sigzero$. At finite doping (Tables~\ref{tab:fitpard50}-\ref{tab:fitpard5}) the slope depends on chemical potential, because Pauli blocking changes the interband response and the constant Drude contribution $D$ shifts the zero to a different part of that response. The symmetry-broken slopes (Table~\ref{tab:fitparsb}) are of comparable magnitude.

\begin{table}[!tbp]
\caption{Linearisation $\chi=\bar\sigma(\bar\omega-\omega)$,
Eq.~\eqref{eq:chilin}, at the zeros used in Figs.~\ref{fig:loss0} and
\ref{fig:loss0fits}, $\mu=0$. The branch generated by each entry saturates at
$\hbar\bar\omega$. $\bar\sigma$ is in units of $\sigzero=e^2/4\hbar$.}
\label{tab:zeros}
\centering\small
\begin{tabular}{llrr}
\toprule
$\theta$ & $\epsilon$ & $\hbar\bar\omega$ (meV) & $\bar\sigma/\sigzero$ \\
\midrule
$1.41^\circ$ & $\infty$ & $56.2$      & $3.07$  \\
$1.41^\circ$ & $10$     & $97.5$      & $2.99$  \\
             &          & $232.6$     & $13.12$ \\
$1.41^\circ$ & $5$      & $138.3$     & $2.65$  \\
             &          & $301.3$ & $40.59$ \\
$1.08^\circ$ & $\infty$ & $16.0$      & $2.55$  \\
$1.08^\circ$ & $10$     & $46.5$      & $2.40$  \\
             &          & $164.7$     & $6.50$  \\
$1.08^\circ$ & $5$      & $78.1$      & $2.00$  \\
             &          & $201.5$ & $16.05$ \\
\bottomrule
\end{tabular}
\end{table}

\begin{table}[!tbp]
\caption{Large background dielectric constant, $\epsilon=50$.  A dagger marks the fixed-energy line fit ($110$ meV at $1.41^\circ$, $90$ meV at $1.08^\circ$) where no clear zero can be identified; the other entry at each filling is the lowest genuine zero of $\chi$. The asterisk marks the available filling used for the nominal
$\mu=200$~meV panel. $\mu$ and $\hbar\bar\omega$ are in units of meV.}
\label{tab:fitpard50}
\centering\small
\begin{tabular}{lrrr}
\toprule
$\theta$ & $\mu$& $\hbar\bar\omega$& $\bar\sigma/\sigzero$ \\
\midrule
$1.41^\circ$ & $50$ & $61.5$ & $1.59$ \\
  &   & $135.8^{\dagger}$ & $14.93$ \\
  & $100$ & $81.6$ & $11.10$ \\
  &   & $128.3^{\dagger}$ & $12.23$ \\
  & $150$ & $61.7$ & $3.09$ \\
  &   & $130.9^{\dagger}$ & $20.32$ \\
  & $200$ & $66.3$ & $7.51$ \\
  &   & $129.4^{\dagger}$ & $18.41$ \\
\addlinespace
$1.08^\circ$ & $50$ & $35.6$ & $5.97$ \\
  &   & $94.1^{\dagger}$ & $25.28$ \\
  & $100$ & $64.3$ & $9.48$ \\
  &   & $126.5^{\dagger}$ & $7.00$ \\
  & $150$ & $51.0$ & $2.74$ \\
  &   & $120.3^{\dagger}$ & $6.60$ \\
  & $161^*$ & $66.1$ & $4.06$ \\
  &   & $119.8^{\dagger}$ & $6.25$ \\
\bottomrule
\end{tabular}
\end{table}

\begin{table}[!tbp]
\caption{Intermediate screening, $\epsilon=10$. $\mu$ and $\hbar\bar\omega$ are in units of meV.}
\label{tab:fitpard10}
\centering\small
\begin{tabular}{lrrr}
\toprule
$\theta$ & $\mu$& $\hbar\bar\omega$& $\bar\sigma/\sigzero$ \\
\midrule
$1.41^\circ$ & $50$ & $49.6$ & $3.34$ \\
  &   & $228.8$ & $12.81$ \\
  &   & $296.9$ & $15.79$ \\
  & $100$ & $116.6$ & $2.64$ \\
  &   & $224.5$ & $11.60$ \\
  &   & $297.0$ & $15.96$ \\
  & $150$ & $112.1$ & $10.35$ \\
  &   & $179.4$ & $6.51$ \\
  &   & $227.4$ & $12.96$ \\
  &   & $295.6$ & $12.15$ \\
  & $200$ & $57.7$ & $2.99$ \\
  &   & $245.7$ & $9.45$ \\
  &   & $306.0$ & $17.78$ \\
\addlinespace
$1.08^\circ$ & $50$ & $164.3$ & $6.64$ \\
  & $100$ & $77.0$ & $6.31$ \\
  &   & $155.5$ & $7.07$ \\
  & $150$ & $85.3$ & $6.13$ \\
  & $200$ & $141.3$ & $22.58$ \\
  &   & $187.9$ & $7.51$ \\
\bottomrule
\end{tabular}
\end{table}

\begin{table}[!tbp]
\caption{Small background dielectric constant, $\epsilon=5$. $\mu$ and $\hbar\bar\omega$ are in units of meV.}
\label{tab:fitpard5}
\centering\small
\begin{tabular}{lrrr}
\toprule
$\theta$ & $\mu$& $\hbar\bar\omega$& $\bar\sigma/\sigzero$ \\
\midrule
$1.41^\circ$ & $50$ & $71.6$ & $4.45$ \\
  &   & $182.6$ & $14.65$ \\
  &   & $300.6$ & $34.39$ \\
  & $100$ & $40.6$ & $5.93$ \\
  &   & $199.2$ & $16.95$ \\
  &   & $294.9$ & $27.75$ \\
  & $150$ & $140.2$ & $2.50$ \\
  &   & $201.6$ & $21.07$ \\
  &   & $293.3$ & $27.23$ \\
  & $200$ & $139.8$ & $12.06$ \\
  &   & $237.5$ & $34.65$ \\
\addlinespace
$1.08^\circ$ & $50$ & $38.3$ & $2.61$ \\
  &   & $201.6$ & $12.64$ \\
  & $100$ & $29.0$ & $1.04$ \\
  &   & $193.5$ & $11.09$ \\
  & $150$ & $107.5$ & $14.28$ \\
  &   & $217.5$ & $5.80$ \\
  & $200$ & $61.5$ & $3.22$ \\
  &   & $107.5$ & $7.55$ \\
\bottomrule
\end{tabular}
\end{table}

\begin{table}[!tbp]
\caption{Symmetry-broken solutions, as used in
Figs.~\ref{fig:sbdisp20}-\ref{fig:sbfixedq}. The $\mu=40$~meV entries are
anchored at the branch rather than at the zero, as described in the caption of
Fig.~\ref{fig:sbdisp20}. $\mu$ and $\hbar\bar\omega$ are in units of meV.}
\label{tab:fitparsb}
\centering\small
\begin{tabular}{llrrr}
\toprule
phase & $\epsilon$ & $\mu$& $\hbar\bar\omega$& $\bar\sigma/\sigzero$ \\
\midrule
VP       & $20$   & $10$ & $23.7$ & $1.56$ \\
         &        & $20$ & $50.6$ & $6.48$ \\
         &        & $30$ & $52.4$ & $5.42$ \\
         &        & $40$ & $37.9$ & $1.21$ \\
         &        & $50$ & $12.6$ & $0.33$ \\
IVC    & $15$   & $0$ & $62.8$ & $13.54$ \\
         &        & $10$ & $10.5$ & $0.76$ \\
         &        & $20$ & $38.5$ & $3.30$ \\
         &        & $30$ & $42.0$ & $4.25$ \\
         &        & $40$ & $41.4$ & $1.17$ \\
         &        & $50$ & $41.2$ & $1.47$ \\
\bottomrule
\end{tabular}
\end{table}

\begin{table}[!tbp]\centering\small
\caption{Parameters read from the bundled input tables. The first
screening column denotes the Hartree--Fock problem; its $\infty$ input is
combined with $\epsilon=50$ in the RPA loss maps.}\label{tab:params}
\begin{tabular}{llrr}\toprule
$\theta$&$\epsilon$&$\mu_{\max}$ (meV)&cutoff (meV)\\\midrule
$1.41^\circ$ & $\infty$ & 248.7 & 6.20 \\
$1.41^\circ$ & $10$ & 353.9 & 19.30 \\
$1.41^\circ$ & $5$ & 455.7 & 23.70 \\
$1.08^\circ$ & $\infty$ & 165.4 & 3.17 \\
$1.08^\circ$ & $10$ & 245.0 & 10.00 \\
$1.08^\circ$ & $5$ & 315.5 & 22.80 \\
\bottomrule\end{tabular}\end{table}

\clearpage
\bibliography{references}
\end{document}